\documentclass[journal]{IEEEtran}
\expandafter\ifx\csname XeTeXrevision\endcsname\relax
  \usepackage[T1]{fontenc}
  \usepackage[utf8]{inputenc}
  \usepackage{newtxtext,newtxmath}
  \usepackage{microtype}
\else
  \usepackage{newtxmath}
  \usepackage{fontspec}
\fi
\usepackage{amsmath,bm}
\usepackage{booktabs,multirow,array}
\usepackage{graphicx,adjustbox}
\usepackage{placeins,float}
\usepackage{xcolor,tikz}
\usetikzlibrary{arrows.meta,positioning,fit,calc,backgrounds,shapes.geometric}
\usepackage{cite,url,enumitem,etoolbox}
\usepackage[hidelinks]{hyperref}
\hypersetup{pdftitle={PRISM-RF: Cross-Domain RF Fingerprinting With Bounded Phase-Residual Interaction Toward Emitter Attribution in SAGIN},pdfauthor={Zhihan Zeng; Kaihe Wang; Zhongpei Zhang; Tomoaki Ohtsuki}}
\graphicspath{{./}}

\newcommand{\reservedart}[3]{%
\IfFileExists{#1.pdf}{\includegraphics[width=.92\linewidth]{#1.pdf}}{%
\IfFileExists{#1.png}{\includegraphics[width=.92\linewidth]{#1.png}}{%
\fbox{\begin{minipage}[c][#3][c]{.96\linewidth}\centering
\sffamily\small #2\par\vspace{5pt}
\normalfont\footnotesize Artwork file missing from the submission package.
\end{minipage}}}}}
\newcommand{\E}{\mathbb{E}}
\newcommand{\R}{\mathbb{R}}

\newcommand{\CE}{\operatorname{CE}}
\newcommand{\KL}{\operatorname{KL}}
\newcommand{\cat}{\operatorname{Cat}}
\newcommand{\DW}{\operatorname{DW}}
\newcommand{\PW}{\operatorname{PW}}
\newcommand{\BN}{\operatorname{BN}}
\newcommand{\softmax}{\operatorname{softmax}}

\newcommand{\panel}[3]{\begin{minipage}[t]{#1\linewidth}\centering\includegraphics[width=.94\linewidth,trim=0 17bp 0 3bp,clip]{#2}\par\vspace{.5pt}{\footnotesize #3}\end{minipage}}
\newcommand{\newpanel}[3]{\begin{minipage}[t]{#1\linewidth}\centering\includegraphics[width=.94\linewidth]{#2}\par\vspace{.5pt}{\footnotesize #3}\end{minipage}}

\newtheorem{proposition}{Proposition}
\selectfont
\makeatletter
\patchcmd{\section}{3.0ex plus 1.5ex minus 1.5ex}{1.38ex plus .25ex minus .2ex}{}{}
\patchcmd{\section}{0.7ex plus 1ex minus 0ex}{.40ex plus .1ex}{}{}
\patchcmd{\subsection}{3.5ex plus 1.5ex minus 1.5ex}{1.0ex plus .2ex minus .15ex}{}{}
\patchcmd{\subsection}{0.7ex plus .5ex minus 0ex}{.30ex plus .08ex}{}{}
\makeatother
\apptocmd{\thebibliography}{\interlinepenalty10000}{}{}

\begin{document}
\title{PRISM-RF: Cross-Domain RF Fingerprinting With Bounded Phase-Residual Interaction Toward Emitter Attribution in SAGIN}
\author{Zhihan Zeng,~\IEEEmembership{Graduate Student Member,~IEEE}, Kaihe Wang,~\IEEEmembership{Graduate Student Member,~IEEE},\\
Zhongpei Zhang, Tomoaki Ohtsuki,~\IEEEmembership{Senior Member,~IEEE}, Guan Gui, \IEEEmembership{Fellow, IEEE}
\thanks{Zhihan Zeng is with the National Key Laboratory of Wireless Communications, University of Electronic Science and Technology of China, Chengdu, China, e-mail: zzhihan@std.uestc.edu.cn.}%
\thanks{Kaihe Wang and Zhongpei Zhang are with the Shenzhen Institute for Advanced Study, University of Electronic Science and Technology of China, Shenzhen 518110, China, e-mail: khewang@yeah.net; zhangzp@uestc.edu.cn.}%
\thanks{Tomoaki Ohtsuki is with the Department of Information and Computer Science, Keio University, Yokohama 223-8522, Japan, e-mail: ohtsuki@ics.keio.ac.jp.}%
\thanks{Guan Gui is with the College of Telecommunications and Information Engineering, Nanjing University of Posts and Telecommunications, Nanjing 210003, China, e-mail: guiguan@njupt.edu.cn.}
\thanks{Corresponding author: Zhongpei Zhang.}}
\maketitle

\begin{abstract}
Attributing recurring interference in space-air-ground integrated networks (SAGIN) requires associating observed emissions with underlying transmitting hardware across heterogeneous monitoring nodes. Variations in measurement receivers, propagation channels, and acquisition dates distort physical-layer signatures and degrade classifiers under domain shift. We propose PRISM-RF, a cross-domain radio frequency (RF) fingerprinting architecture coupling a multi-scale in-phase and quadrature (IQ) backbone with a parallel phase-differential residual (PDR) branch. The backbone captures hierarchical envelope and quadrature dynamics via complex input coupling, multi-order temporal mixing, and multiplicative interaction, while the PDR branch extracts bounded multi-lag conjugate products that cancel constant phase rotations and inject a feature-gated logit correction that provably preserves high-margin backbone predictions under a sufficient margin condition. Decoupled two-stage source-only training optimizes the backbone under time-frequency mixing before anchoring the residual branch on unmixed waveforms with the backbone frozen. Evaluations on direct Wi-Fi transmissions from WiSig ManyRx across twelve domain holdouts show that PRISM-RF achieves 75.38\%, 73.82\%, and 91.18\% mean macro-F1 under joint, cross-receiver, and cross-date shifts, surpassing TFMix by 6.43, 5.56, and 1.64 percentage points. The proposed residual branch also improves calibration and increases cross-date macro-F1 by 9.79 percentage points under 0~dB added-noise SNR relative to the IQ backbone alone. Carrier frequency offset (CFO) augmentation substantially improves robustness to constant frequency offsets at the expense of reduced clean performance. These results establish the effectiveness of PRISM-RF for cross-domain transmitter identification as a step toward forwarding-hardware attribution, rather than directly validating end-to-end forwarding scenarios.
\end{abstract}


\section{Introduction}
\label{sec:intro}
\IEEEPARstart{T}{he} International Mobile Telecommunications for 2030 and beyond framework identifies ubiquitous connectivity, integrated sensing and communications, and physical-layer security resilience as foundational objectives of future wireless networks~\cite{imt2030}. Space-air-ground integrated networks (SAGIN) unify terrestrial, airborne, and satellite segments to extend coverage across diverse operational environments~\cite{sagin2023}. Across satellite-to-ground and air-to-ground links, adversarial repeaters or meaconers can intercept, delay, and retransmit legitimate waveforms from unmanned aerial vehicles, aircraft, or ground stations. In satellite navigation, replaying authentic waveform components corrupts acquisition, tracking, and pseudorange observables~\cite{spoof2016,gnss_cn02024}. Because forwarding preserves much of the original waveform structure and information content, attribution can exploit physical-layer distortions imparted by the emitting RF transmit chain, potentially enabling distributed observers to associate recurring interference sources across space and time.

RF fingerprinting, also termed specific emitter identification, associates received waveforms with physical transmitters despite shared protocols and identical digital payloads~\cite{oracle2019,rfdna2019}. Across spatially distributed SAGIN monitors, transmitter signatures are inevitably coupled with heterogeneous measurement front ends, time-varying multipath channels, oscillator offsets, and multi-day environmental drift. Controlled multi-code and multi-receiver measurements~\cite{pca_rf2025,Zeng2026DualStreamGNSSJamming} show that classifiers trained under narrow observation conditions latch onto message and receiver artifacts, while large-scale Wi-Fi captures in WiSig~\cite{wisig2022} exhibit steep accuracy drops on unseen receivers and later dates. Forwarding links add an upstream reception and delay cascade prior to retransmission, making cross-domain emitter generalization across receivers and dates an important step toward reliable hardware attribution in heterogeneous SAGIN environments. However, robustness to receiver and temporal shifts alone does not establish robustness to the additional distortions introduced by forwarding cascades.

Recent domain-generalization studies mitigate observation shifts through spectral-quotient representations~\cite{sq2024}, cross-domain time-frequency mixing~\cite{tfmix2025}, and single-source shortcut suppression~\cite{shortcut2025}. Even so, an intrinsic representation trade-off persists between raw baseband waveforms and differential phase coordinates. Raw in-phase and quadrature (IQ) waveforms preserve fine-grained envelope nonlinearities and cross-quadrature coupling critical for transmitter discrimination, yet remain vulnerable to receiver phase rotations and filter coloration. Differential phase products cancel constant phase offsets analytically and highlight local relative-phase dynamics, yet the loss of absolute IQ trajectory information can limit their standalone discriminative capability. Moreover, differential phase products remain susceptible to noise and carrier frequency offset (CFO). Consequently, neither representation alone necessarily provides sufficient discriminability and robustness under heterogeneous observation conditions. A key challenge is therefore how to exploit their complementary information without allowing unreliable differential-phase features to override reliable IQ-based decisions.

To address this trade-off, we propose PRISM-RF, a Phase-Residual Interaction network with Scale Mixing that couples a high-capacity primary IQ backbone with a bounded phase-differential residual (PDR) corrector through asymmetric representation decoupling. A complex-valued input stem couples I and Q coordinates before a three-stage hierarchy integrates multi-order temporal mixing~\cite{moga2024} with multiplicative feature interaction~\cite{star2024} across localized transients and multi-symbol spans. In parallel, a lightweight PDR branch extracts bounded multi-lag conjugate products invariant to constant phase rotations and injects a hyperbolic-tangent-bounded logit adjustment scaled by a feature-conditioned gate. Unlike conventional feature fusion, this asymmetric architecture assigns the primary classification role to the IQ backbone and restricts the influence of the PDR branch to a bounded residual correction. This bounded formulation provably preserves the predicted class of high-margin backbone decisions while allowing the PDR branch to refine ambiguous or corrupted observations. The guarantee concerns prediction preservation rather than prediction correctness. PRISM-RF is optimized in two decoupled source-only stages: Stage~1 trains the IQ backbone under cross-domain time-frequency augmentation, and Stage~2 freezes the backbone to train the PDR branch and gate on unmixed source waveforms with confident-teacher Kullback--Leibler anchoring, avoiding artificial quadratic cross-emitter terms in the phase-differential representation and limiting branch co-adaptation.

We evaluate PRISM-RF on raw ManyRx captures from WiSig~\cite{wisig2022} across joint receiver-date, cross-receiver, and cross-date shifts. Because WiSig records direct Wi-Fi transmissions rather than live or replayed jammer waveforms, these experiments evaluate cross-domain transmitter identification as a step toward forwarding-hardware attribution and do not directly validate end-to-end forwarding cascades. The main contributions are summarized as follows:
\begin{enumerate}[label=\arabic*),leftmargin=1.6em,labelsep=.4em,itemsep=1.0pt,topsep=1.5pt,parsep=0pt,partopsep=0pt]
\item We formulate emitter hardware attribution in heterogeneous SAGIN monitoring and evaluate cross-domain RF fingerprinting across unseen receivers and dates on direct Wi-Fi transmissions as a step toward forwarding-hardware attribution, explicitly delineating the unvalidated cascade stages of live and replayed forwarding links.
\item We propose PRISM-RF, pairing a multi-scale multiplicative IQ backbone with a feature-gated, bounded PDR branch, an analytical logit-margin preservation guarantee, and a decoupled two-stage source-only training scheme designed to avoid artificial cross-emitter lag terms in Stage~2 and limit branch co-adaptation.
\item Across twelve receiver and date holdouts and twenty baselines on WiSig ManyRx, PRISM-RF outperforms TFMix on all eight receiver-related holdouts by 6.43 and 5.56 percentage points in mean joint and cross-receiver macro-F1, supported by matched-parent ablations, hierarchical statistical tests, gate and margin diagnostics, epoch-budget controls, and CFO mitigation experiments.
\end{enumerate}

\section{Related Work}
\label{sec:related}
Navigation and satellite emitter fingerprinting has been studied across multiple receiver processing stages. Wang \emph{et al.} compare pre-correlation and post-correlation features on field recordings~\cite{gnss_navitec2022}, and Zhang \emph{et al.} combine post-correlation noise statistics with a convolutional autoencoder for spoofing detection~\cite{gnss_cae2023}. Variational autoencoders have been paired with recurrent extractors~\cite{vae_gnss2024} and despread grayscale representations~\cite{vae_gps2024} for satellite transmitter identification. Zhang \emph{et al.} investigate emitter identification across single-hop and relaying links via the Hilbert--Huang transform~\cite{relay_hht2016}, while Ghizzo \emph{et al.} analyze carrier-to-noise-density ratio distortion under meaconing interference~\cite{gnss_cn02024}.

Statistical RF distinct native attribute descriptors summarize amplitude, phase, and instantaneous-frequency moments across waveform subregions~\cite{rfdna2019,Zeng2026PhysicsGuidedMoE}, whereas Diedericks and du Plessis expose severe message and receiver shortcuts under multi-receiver evaluation~\cite{pca_rf2025}. Deep baseband models include complex-valued neural networks for quadrature coupling~\cite{cvnn2021} and convolutional networks for bit-similar transmitters~\cite{oracle2019}. Environmental invariance has been pursued through parametric impairment modeling~\cite{impairment2022}, spectral-quotient ratios~\cite{sq2024}, adaptive finite-impulse-response filtering~\cite{deepfir2021}, and causal intervention~\cite{causal2024}. Operating directly on passive baseband IQ windows avoids reliance on known pilot symbols or active transmitter control.

Data augmentation and domain-invariant learning offer complementary generalization pathways. TFMix perturbs time and spectral magnitudes across source domains~\cite{tfmix2025}, SigMix interpolates across time and receivers~\cite{sigmix2025}, and adaptive semantic augmentation performs multiresolution feature interpolation~\cite{asa2025}. Receiver-agnostic representations have also been explored via cross-receiver alignment~\cite{riei2025}, Fourier-phase distillation~\cite{dife2025}, information-bottleneck regularization~\cite{ib_rff2026}, and multiscale convolutional attention with single-source shortcut suppression~\cite{shortcut2025}.

Modern representation backbones motivate multi-scale temporal and channel interaction. MogaNet aggregates multi-order dilated depthwise context~\cite{moga2024}, and StarNet establishes implicit high-order representations via elementwise multiplication~\cite{star2024}. TSLANet integrates adaptive spectral blocks with interactive convolutions~\cite{tslanet2024}, and P3MC adapts related modules to few-shot emitter identification~\cite{p3mc2025}. General domain-generalization benchmarks further encompass empirical risk minimization, Mixup~\cite{mixup2018}, meta-learning for domain generalization~\cite{mldg2018}, correlation alignment~\cite{coral2016}, maximum mean discrepancy~\cite{dan2015}, domain-adversarial networks~\cite{dann2015}, group distributionally robust optimization~\cite{groupdro2020}, variance risk extrapolation~\cite{vrex2021}, invariant risk minimization~\cite{irm2019}, MixStyle~\cite{mixstyle2021}, and representation self-challenging~\cite{rsc2020}. PRISM-RF advances beyond flat feature concatenation by coupling a multi-scale multiplicative IQ hierarchy with a margin-protected, two-stage differential-phase residual.

\section{Scenario and Problem Formulation}
\label{sec:scenario}
\begin{figure}[!t]
\centering
\reservedart{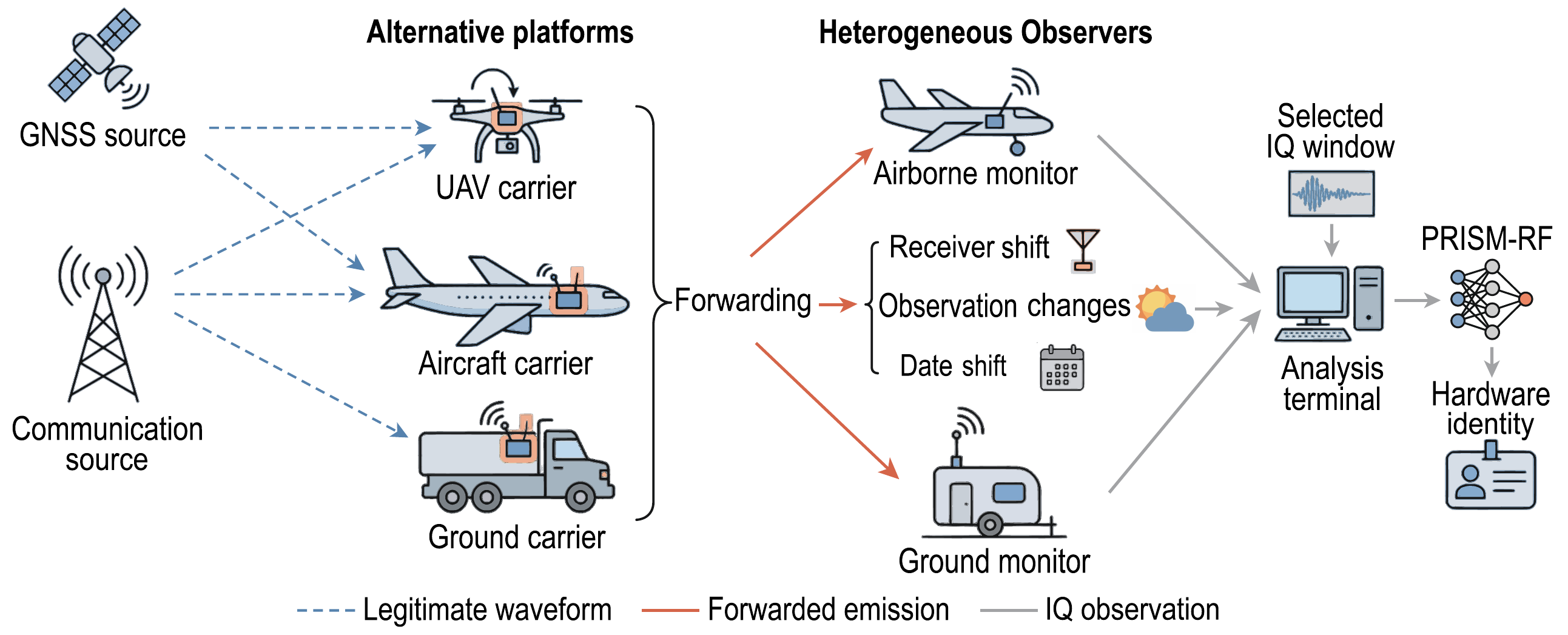}{Fig. 1. SAGIN monitoring and emitting-hardware attribution}{25mm}
\caption{Conceptual emitting-hardware attribution in a space-air-ground monitoring architecture, associating observed transmissions with registered RF transmit chains across heterogeneous receivers and acquisition epochs.}
\label{fig:scenario}
\end{figure}

Fig.~\ref{fig:scenario} depicts the motivating SAGIN monitoring architecture, in which legitimate communication and navigation links coexist with repeaters mounted on unmanned aerial vehicles, aircraft, or ground vehicles. Distributed ground and airborne monitoring stations observe emissions through distinct propagation channels, receiver front ends, and acquisition epochs, seeking to associate isolated bursts with registered emitting hardware independently of the carrier platform.

Let $s_a(t)$ denote the complex baseband waveform of legitimate source $a$. The signal entering forwarding device $k$ is modeled as
\begin{equation}
 v_k(t)=\mathcal{R}^{\mathrm{in}}_k\!\left[\sum_{a=1}^{A}(h_{ak}*s_a)(t)+n_k(t)\right],
 \label{eq:jammerinput}
\end{equation}
where $h_{ak}$ is the upstream propagation response, $n_k(t)$ is input noise, and $\mathcal{R}^{\mathrm{in}}_k$ represents the repeater receive chain. The retransmitted waveform is
\begin{equation}
 u_k(t)=\mathcal{T}_k\!\left[\mathcal{D}_{\tau_k}v_k(t)\right],
 \label{eq:jammerout}
\end{equation}
where $\mathcal{D}_{\tau_k}$ denotes either a real-time forwarding delay in live repeaters or a stored-waveform record-and-replay operator in meaconers, and $\mathcal{T}_k$ captures the power-amplifier nonlinearity, quadrature imbalance, and phase noise of the emitting RF transmit chain. Monitoring node $q$ observes
\begin{equation}
\begin{split}
 r_q(t)=\mathcal{R}_q\!\Bigg[&\sum_{a=1}^{A}(h^{\mathrm{dir}}_{aq}*s_a)(t)\\
 &+\sum_{k=1}^{K}(h_{kq}*u_k)(t)+w_q(t)\Bigg],
\end{split}
\label{eq:observation}
\end{equation}
where $\mathcal{R}_q$ is the measurement receiver front end, $h^{\mathrm{dir}}_{aq}$ and $h_{kq}$ are channel responses, and $w_q(t)$ is thermal noise. Given an isolated baseband window $X\in\R^{2\times L}$ of length $L=256$ complex samples, the classifier predicts the hardware identity among $C$ registered emitters across unseen observation domains.

\subsection{Identity, Learning Task, and Experimental Scope}
Let $y\in\{1,\ldots,C\}$ denote the emitting-hardware class and $d$ denote the observation domain defined by measurement receiver hardware, acquisition date, and propagation geometry. Training, validation, and testing share the class set $\{1,\ldots,C\}$ across strictly disjoint domain partitions. At inference, the classifier $p_\theta(y\mid X)$ receives only raw IQ samples, while domain metadata are used exclusively to construct disjoint splits and source-balanced training batches.

On the public WiSig ManyRx benchmark~\cite{wisig2022}, multi-receiver and multi-date Wi-Fi recordings model the direct-emitter observation link
\begin{equation}
 x_{i,q}(t)=\mathcal{R}_q\!\left[(h_{iq}*\mathcal{T}_i[s_{\mathrm{WiFi}}])(t)+w_q(t)\right],
 \label{eq:deviceobservation}
\end{equation}
where $s_{\mathrm{WiFi}}$ is the transmitted Wi-Fi frame and the objective is to identify $\mathcal{T}_i$ across unseen measurement receivers $\mathcal{R}_q$, channels $h_{iq}$, and dates. Because WiSig contains direct transmissions from Wi-Fi devices rather than signals emitted by forwarding jammers, our experiments evaluate cross-domain identification of transmitting hardware as a prerequisite for forwarding-device attribution; they do not directly establish performance in practical forwarding scenarios, where upstream repeater receive chains $\mathcal{R}^{\mathrm{in}}_k$, real-time delay or stored-replay operations $\mathcal{D}_{\tau_k}$, and direct-plus-forwarded signal superposition in~\eqref{eq:observation} introduce additional cascade challenges. Given labeled source data $\mathcal{D}_s=\{(X_b,y_b,d_b)\}_{b=1}^{N_s}$, Stage-1 parameters minimize the augmented source cross-entropy
\begin{equation}
 \widehat{\mathcal{L}}(\theta)=\E_{(X,y)\sim\mathcal{D}_s,\,\xi}
 \left[\CE\!\left(p_\theta(\mathcal{A}_{\xi}(X)),\widetilde y_\xi\right)\right],
 \label{eq:training}
\end{equation}
where $\mathcal{A}_{\xi}$ is the stochastic cross-domain augmentation operator and $\widetilde y_\xi$ is the associated mixed label distribution.

\section{Proposed Method}
\label{sec:method}
\subsection{Unified Architecture and Complementary Design Rationale}
\begin{figure*}[!t]
\centering
\reservedart{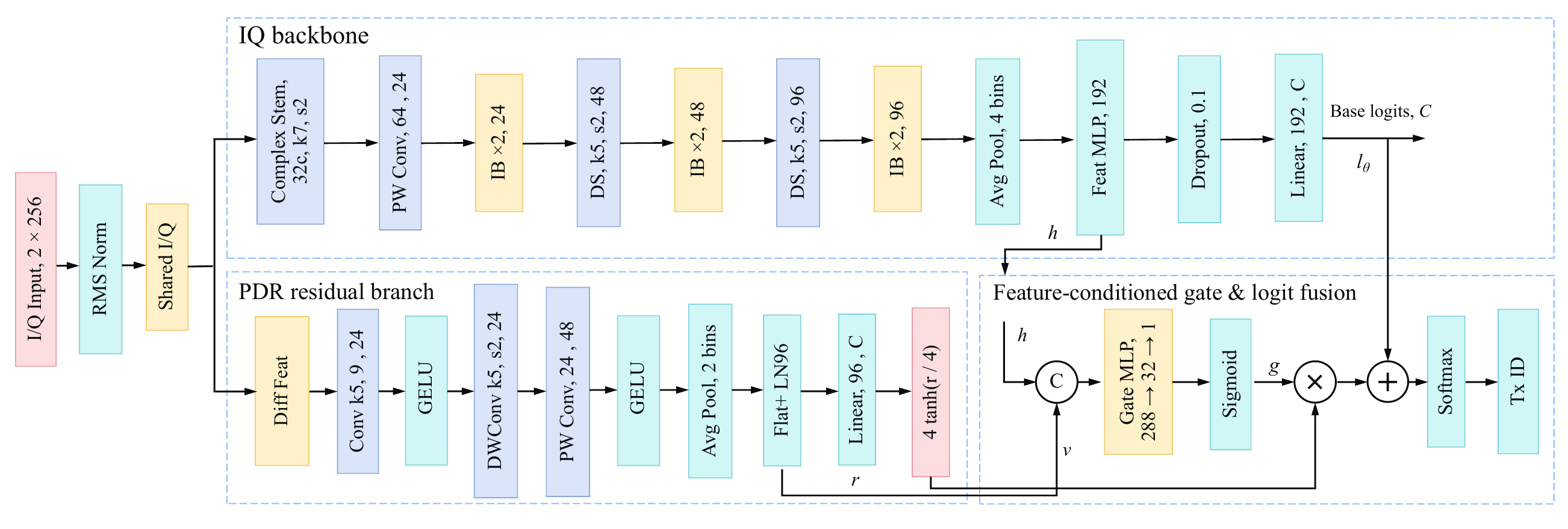}{Fig. 2. PRISM-RF: temporal-interaction backbone and gated differential residual}{40mm}
\caption{PRISM-RF architecture. A multi-scale IQ backbone and a parallel phase-differential residual branch process the normalized IQ window, and their concatenated embeddings drive a feature-conditioned gate $g(X)$ that scales a bounded hyperbolic-tangent logit correction $\delta(X)$.}
\label{fig:architecture}
\end{figure*}

As illustrated in Fig.~\ref{fig:architecture}, PRISM-RF processes each root-mean-square normalized IQ window through two parallel, asymmetric pathways. A multi-scale temporal-interaction IQ backbone maps $X$ to a 192-dimensional embedding $h_\theta(X)$ and primary logits $\ell_\theta(X)\in\R^C$, while a lightweight PDR branch extracts a 96-dimensional embedding $v(X)$ and residual logits $r(X)\in\R^C$. The concatenated vector $[h_\theta(X),v(X)]$ drives a scalar gate $g(X)\in(0,1)$ that scales a bounded logit residual $\delta(X)$ added to $\ell_\theta(X)$ prior to softmax.

PRISM-RF is built around complementary representation decoupling with bounded logit authority. Multi-scale IQ convolutions capture joint amplitude-to-amplitude, amplitude-to-phase, and quadrature-skew nonlinearities across symbol spans while remaining sensitive to global phase rotations and receiver filter responses. Conversely, multi-lag conjugate products cancel arbitrary constant phase rotations analytically while discarding absolute constellation geometry needed for standalone multi-receiver separation. Constraining the differential pathway to a feature-gated, hyperbolic-tangent-bounded logit correction protects confident IQ-backbone decisions while supplying phase-invariant corrective evidence on low-margin or corrupted windows.

\subsection{Multi-Scale IQ Backbone}
For complex samples $z_n=I_n+\mathrm{j}Q_n$, root-mean-square normalization produces
\begin{equation}
 \bar z_n=\frac{z_n}{\sqrt{\max\!\left\{L^{-1}\sum_{m=0}^{L-1}|z_m|^2,10^{-12}\right\}}},
 \label{eq:rms}
\end{equation}
standardizing per-window power while preserving relative envelope variations and instantaneous phase. Using real kernels $W_R,W_I$ and biases $b_R,b_I$, complex one-dimensional convolution computes
\begin{align}
 Y_R&=W_R*X_R-W_I*X_I+b_R,\\
 Y_I&=W_R*X_I+W_I*X_R+b_I.
 \label{eq:complex}
\end{align}
A kernel-seven, stride-two complex stem maps one complex input channel to 32 complex channels, and the resulting 64 real channels pass through batch normalization, a Gaussian error linear unit activation, a pointwise projection to 24 real channels, batch normalization, and a second activation.

Given stage features $H\in\R^{B_{\mathrm{sz}}\times C_{\mathrm{ch}}\times T}$, a kernel-five depthwise convolution is partitioned across channels in the ratio $1:3:4$ as
\begin{equation}
 [U_0,U_1,U_2]=\operatorname{Split}_{1:3:4}\!\left(\DW_{5,1}(H)\right),
\end{equation}
followed by parallel dilated depthwise aggregation~\cite{moga2024}:
\begin{equation}
 \mathcal{M}(H)=\PW\!\left(\cat[U_0,\DW_{5,2}(U_1),\DW_{7,3}(U_2)]\right),
 \label{eq:multiscale}
\end{equation}
where the subscripts denote kernel length and dilation factor. Together with $\DW_{5,1}$, the three branches span effective receptive fields of 5, 13, and 23 samples, capturing both sub-symbol transient ringing and multi-symbol envelope structure prior to cross-channel pointwise projection.

From $V=\BN(\mathcal{M}(H))$, a pointwise expansion forms two $2C_{\mathrm{ch}}$-channel branches for multiplicative interaction~\cite{star2024}:
\begin{equation}
 [A,B]=\PW_{C_{\mathrm{ch}}\rightarrow4C_{\mathrm{ch}}}(V),\qquad
 S=\operatorname{ReLU}(\widetilde A)\odot B,
 \label{eq:product}
\end{equation}
where $\widetilde A=\min\{A,6\}$ clips the activated branch to $[0,6]$ elementwise. The block update is
\begin{equation}
 H^+=H+\gamma\odot\DW_{7,1}\!\left(\BN\!\left(\PW_{2C_{\mathrm{ch}}\rightarrow C_{\mathrm{ch}}}\!\left(\operatorname{Drop}(S)\right)\right)\right),
 \label{eq:block}
\end{equation}
with dropout rate $0.1$ and learnable channel scale $\gamma$ initialized to $0.01$. Elementwise multiplication induces implicit second-order cross-channel interactions without quadratic parameter growth; a parameter-matched additive control replaces~\eqref{eq:product} with
\begin{equation}
 S_{\mathrm{add}}=\frac{\operatorname{ReLU}(\widetilde A)+B}{\sqrt{2}}.
 \label{eq:additive}
\end{equation}
Three hierarchical stages of 24, 48, and 96 channels with two blocks per stage and kernel-five stride-two downsampling map $L=256$ inputs across temporal lengths 128, 64, and 32. Four-bin adaptive average pooling yields 384 features, projected through a linear layer, layer normalization, and activation to $h_\theta(X)\in\R^{192}$, followed by dropout and a linear classifier producing $\ell_\theta(X)\in\R^C$.

\subsection{Phase-Differential Residual Branch and Bounded Fusion}
\label{sec:extension}
From the normalized complex waveform $\bar z_n$, the PDR branch computes bounded multi-lag conjugate products
\begin{equation}
 q_k[n]=\frac{\bar z_n\bar z^*_{n-k}}{1+|\bar z_n\bar z^*_{n-k}|},\qquad
 k\in\mathcal{K}=\{1,2,4,8\}.
 \label{eq:lag}
\end{equation}
Stacking $\log(1+|\bar z_n|)$ with the real and imaginary parts of $\{q_k[n]\}_{k\in\mathcal{K}}$ over the common valid support $n=8,\ldots,255$ forms a $9\times248$ input tensor free of boundary padding artifacts. At the $25\text{~MS/s}$ WiSig sampling rate, the dyadic lags $\mathcal{K}=\{1,2,4,8\}$ span $40$ to $320\text{~ns}$, capturing sample-level phase velocity at $k\in\{1,2\}$ and intra-symbol phase curvature at $k\in\{4,8\}$ while remaining below the $20$-sample $800\text{~ns}$ IEEE 802.11 short training symbol period to preserve valid temporal support and burst-masking resilience. Under a constant phase offset $z'_n=z_n\exp(\mathrm{j}\phi)$, $|\bar z'_n|=|\bar z_n|$ and $\bar z'_n(\bar z'_{n-k})^*=\bar z_n\bar z^*_{n-k}$, yielding exact invariance $q'_k[n]=q_k[n]$. Under a normalized CFO $\nu$ in cycles per sample, $z'_n=z_n\exp(\mathrm{j}2\pi\nu n)$, each lag channel experiences a lag-proportional phase rotation
\begin{equation}
 q'_k[n]=q_k[n]\exp(\mathrm{j}2\pi\nu k),
 \label{eq:cfo}
\end{equation}
defining the analytical boundary of uncompensated first-order conjugate products under linear phase ramps.

The PDR encoder maps the 9 channels to 24 via a kernel-five convolution, 6-group normalization, and activation, followed by stride-two depthwise kernel-five and pointwise $24\rightarrow48$ convolutions, 8-group normalization, activation, two-bin adaptive pooling, and layer normalization to produce $v(X)\in\R^{96}$, with a zero-initialized linear layer outputting $r(X)\in\R^C$. Given $[h_\theta(X),v(X)]\in\R^{288}$, bounded logit fusion computes
\begin{align}
 g(X)&=\sigma\!\left(\psi([h_\theta(X),v(X)])\right),\\
 \delta(X)&=B_{\max}\,g(X)\tanh\!\left(r(X)/B_{\max}\right),\\
 \ell_{\mathrm{PRISM}}(X)&=\ell_\theta(X)+\delta(X),
 \label{eq:fusion}
\end{align}
with default bound $B_{\max}=4$, sigmoid $\sigma$, and gate network $\psi$ comprising layer normalization on 288 features, a $288\rightarrow32$ linear layer, activation, and a $32\rightarrow1$ linear output. Zero-initializing the output layers of $\psi$ and $r(X)$ sets initial $g(X)=0.5$ and $\delta(X)=0$, starting Stage~2 from exact functional equivalence with the frozen backbone.

\begin{proposition}
Let $c=\arg\max_j \ell_{\theta,j}(X)$ be unique and define the backbone top-two logit margin $m(X)=\ell_{\theta,c}(X)-\max_{j\ne c}\ell_{\theta,j}(X)$. Under~\eqref{eq:fusion} with $B_{\max}=4$, if $m(X)>8g(X)$, then $\arg\max_j \ell_{\mathrm{PRISM},j}(X)=c$.
\end{proposition}
Because $|\delta_j(X)|\le 4g(X)$ for every class $j$, each competing class $j\ne c$ satisfies $[\ell_{\theta,c}+\delta_c]-[\ell_{\theta,j}+\delta_j]\ge m(X)-8g(X)>0$, guaranteeing preservation of the backbone class prediction rather than ground-truth correctness. Setting $B_{\max}=4$ balances this margin guarantee against recovery authority under heavy noise, whereas tighter bounds restrict low-SNR correction and unbounded residuals forfeit finite margin protection.

\subsection{Decoupled Two-Stage Training and CFO Mitigation}
\label{sec:source_training}
Stage~1 optimizes the IQ backbone under cross-domain waveform interpolation and spectral perturbation~\cite{tfmix2025}. For each window $b\in\{1,\ldots,B_{\mathrm{sz}}\}$ in a source-balanced minibatch, a peer index $\nu(b)$ is drawn uniformly from a distinct source domain $d_{\nu(b)}\ne d_b$ to form
\begin{align}
 \widetilde X_b&=\lambda X_b+(1-\lambda)X_{\nu(b)},\\
 \widetilde y_b&=\lambda e_{y_b}+(1-\lambda)e_{y_{\nu(b)}},\quad
 \lambda\sim\operatorname{Beta}(0.7,0.7),
\end{align}
where $e_y\in\{0,1\}^C$ is the one-hot label vector. Denoting by $Z_b[m]=\mathcal{F}(\widetilde z_b)[m]$ for $m\in\{0,\ldots,L-1\}$ the $L$-point orthonormal discrete Fourier transform of $\widetilde z_b=\widetilde X_{b,0}+\mathrm{j}\widetilde X_{b,1}$ and by $\pi(b)$ a random batch permutation, spectral perturbation constructs
\begin{equation}
 \begin{aligned}
 Z'_b[m]={}&\Big[(1-a)|Z_b[m]|+a|Z_{\pi(b)}[m]|\Big]\\
 &\times\exp\!\Big(\mathrm{j}\big(\arg Z_b[m]+\epsilon_b[m]\big)\Big),
 \end{aligned}
 \label{eq:spectral_perturb}
\end{equation}
with magnitude-mixing weight $a$ drawn uniformly from $[0,0.9]$ and independent bin-wise phase jitter $\epsilon_b[m]$ drawn uniformly from $[-0.01,0.01]$. The inverse orthonormal discrete Fourier transform yields $\mathcal{A}_\xi(X_b)$ for cross-entropy optimization against $\widetilde y_b$.

Optimizing the IQ backbone and PDR branch jointly under~\eqref{eq:spectral_perturb} introduces artificial cross-emitter quadratic lag terms $\lambda(1-\lambda)(z_b[n]z^*_{\nu(b)}[n-k]+z_{\nu(b)}[n]z^*_b[n-k])$ whenever $y_b\ne y_{\nu(b)}$, exposes the residual head to soft-label interpolation underconfidence, and allows simultaneous gradient updates to co-adapt across branches. Stage~2 therefore loads the validation-selected Stage-1 checkpoint, freezes all backbone weights and batch-normalization statistics in evaluation mode, and updates only the PDR encoder, residual head, and gate on unmixed source windows. Letting $p_0=\softmax(\ell_\theta)$, $p_1=\softmax(\ell_{\mathrm{PRISM}})$, and $a_b=\mathbf{1}[\arg\max p_0(X_b)=y_b]\mathbf{1}[\max p_0(X_b)\ge 0.5]$, the Stage-2 objective is
\begin{equation}
 \mathcal{L}_{\mathrm{PDR}}=
 \frac{1}{B_{\mathrm{sz}}}\sum_{b}\CE(p_1(X_b),y_b)
 +0.05\mathcal{L}_{\mathrm{anchor}}
 +0.001\mathcal{L}_{\mathrm{res}},
 \label{eq:pdrloss}
\end{equation}
with distillation temperature $T_d=2$ and regularization terms
\begin{align}
 \mathcal{L}_{\mathrm{anchor}}&=
 \frac{T_d^2\sum_b a_b\KL(p_0^{(T_d)}(X_b)\Vert p_1^{(T_d)}(X_b))}
 {\max(1,\sum_b a_b)},\\
 \mathcal{L}_{\mathrm{res}}&=\frac{1}{B_{\mathrm{sz}}C}\sum_{b=1}^{B_{\mathrm{sz}}}\|\delta(X_b)\|_2^2.
\end{align}

\label{sec:cfo_mitigation}
To address Doppler-induced linear phase ramps in mobile SAGIN links as characterized in~\eqref{eq:cfo}, we formulate two complementary CFO mitigation extensions. Under CFO augmentation, each training waveform in both stages is multiplied with probability $0.85$ by a random phase ramp $\exp(\mathrm{j}2\pi\nu_{\mathrm{aug}}n)$ with $\nu_{\mathrm{aug}}$ sampled uniformly from $[-0.005,0.005]$ cycles per sample, corresponding to $\pm 125\text{~kHz}$ at $25\text{~MS/s}$, encouraging phase-ramp-invariant feature extraction. Alternatively, blind periodic-autocorrelation CFO compensation exploits repetitive burst preambles without class or domain supervision by estimating coarse offset over candidate short-symbol lags $d\in\{16,20,24\}$ across the initial $L_{\mathrm{pre}}=180$ samples, locking onto the $20$-sample IEEE 802.11 short training field periodicity at $25\text{~MS/s}$:
\begin{equation}
 \begin{aligned}
 d^*&=\arg\max_{d\in\{16,20,24\}}\frac{\left|\sum_{n=d}^{L_{\mathrm{pre}}-1}\bar z_n\bar z^*_{n-d}\right|}{\sum_{n=d}^{L_{\mathrm{pre}}-1}|\bar z_n|^2},\\
 \hat\nu(X)&=\frac{\arg\!\left(\sum_{n=d^*}^{L_{\mathrm{pre}}-1}\bar z_n\bar z^*_{n-d^*}\right)}{2\pi d^*}.
 \end{aligned}
 \label{eq:cfo_comp}
\end{equation}
De-rotating $\tilde z_n=\bar z_n\exp(-\mathrm{j}2\pi\hat\nu(X)n)$ prior to both branches and normalizing each lag channel $\tilde z_n\tilde z^*_{n-k}$ by its window-mean unit phasor removes residual linear phase progression.

\subsection{Component and Gating Controls}
In Table~\ref{tab:components}, \emph{Without PDR} evaluates the frozen Stage-1 IQ backbone directly; \emph{Raw-delay residual} preserves the exact PDR topology, gate, objective, and Stage-2 schedule while replacing $\{q_k[n]\}$ with aligned delayed IQ samples $\{\bar z_{n-k}\}_{k\in\{1,2,4,8\}}$ plus log-envelope; \emph{Without PDR and multi-order mixing} replaces~\eqref{eq:multiscale} with a single $\DW_{7,1}$ layer; and \emph{Without PDR, additive interaction} substitutes~\eqref{eq:additive} for~\eqref{eq:product}. Across all 60 matched fold-and-seed runs in Table~\ref{tab:pdr_gating_exact}, static gates $g\equiv 0.5$ and $g\equiv 1.0$, a learned input-independent scalar gate $g=\sigma(w_0)$, an unbounded residual $\delta=g(X)r(X)$, a tight bound $B_{\max}=1$, a single-lag branch $\mathcal{K}=\{1\}$, and \emph{Stage-2 with TFMix, 8 epochs}, which feeds cross-domain time-frequency mixed waveforms and interpolated labels during the 8-epoch residual update, are all initialized from the identical 60 frozen Stage-1 parent checkpoints, whereas joint one-stage end-to-end models and standalone PDR classifiers train from scratch for 32 epochs on identical splits and random seeds.

\section{Experimental Protocol}
\label{sec:protocol}
\subsection{Dataset, Domain Matrix, and Split Integrity}
Experiments use the raw, non-equalized ManyRx subset of WiSig~\cite{wisig2022}, containing $C=10$ Wi-Fi transmitters, $32$ USRP measurement receivers, four acquisition dates $D_0,\ldots,D_3$ corresponding to March 1, 8, 15, and 23, 2021, and $L=256$ complex samples per window at $25\text{~MS/s}$. Using deterministic seed 20260923, the $32$ receivers are shuffled once into four disjoint eight-receiver groups $G_0,G_1,G_2,G_3$, forming a $4\times4$ domain grid over $(G_r,D_t)$. For fold $f\in\{0,1,2,3\}$ with validation index $v=(f-1)\bmod 4$ and source index set $\mathcal{S}_f=\{0,1,2,3\}\setminus\{f,v\}$, the joint receiver-date protocol assigns $(G_f,D_f)$ to testing, $(G_v,D_v)$ to validation, and $\bigcup_{r\in\mathcal{S}_f,\,t\in\mathcal{S}_f}(G_r,D_t)$ covering 16 receivers across two dates to training, sharing zero receivers and zero dates across partitions. The cross-receiver protocol fixes acquisition date $D_0$ on March~1 and assigns $\bigcup_{r\in\mathcal{S}_f}(G_r,D_0)$, $(G_v,D_0)$, and $(G_f,D_0)$ to training, validation, and testing. The cross-date protocol fixes receiver 1-1, the earliest metadata receiver capturing all ten classes across all four dates, and assigns $\{D_t\}_{t\in\mathcal{S}_f}$, $D_v$, and $D_f$ to training, validation, and testing.

Each joint or cross-receiver fold retains 6,000 training, 2,560 validation, and 2,560 test windows balanced across classes and domains at 600 training and 256 evaluation windows per class, while each cross-date fold retains 4,000 training, 2,000 validation, and 2,000 test windows. Every 256-sample WiSig observation originates from the preamble of a distinct transmitted Wi-Fi packet rather than sliding sub-windows, and split construction enforces disjoint row indices, disjoint transmitter-receiver-date capture sessions, and SHA-256 exact-duplicate rejection across all partitions. Under the joint and cross-date protocols, strictly disjoint acquisition dates physically preclude concurrent multi-receiver capture of the same over-the-air frame across partitions. Under the same-day cross-receiver protocol on March~1, public WiSig archives index recordings solely by transmitter, receiver, and date without global over-the-air packet identifiers or synchronized timestamps, so disjoint receiver sessions exclude intra-receiver and exact-waveform overlap while leaving potential multi-receiver co-reception of concurrent transmissions unindexed.

\begin{table*}[t]
\centering\footnotesize
\caption{Clean cross-domain identification on WiSig ManyRx in percent. Values report the mean and sample standard deviation across four fold means over five runs per fold, with bold and underline marking the top two results.}
\label{tab:main}
\setlength{\tabcolsep}{5.2pt}\renewcommand{\arraystretch}{0.92}
\begin{adjustbox}{max width=\linewidth}
\begin{tabular}{lrrrrrr}
\toprule
Method & Joint F1 & Joint Acc. & Receiver F1 & Receiver Acc. & Date F1 & Date Acc. \\
\midrule
PRISM-RF & \textbf{75.38\,$\pm$\,2.46} & \textbf{75.94\,$\pm$\,2.31} & \textbf{73.82\,$\pm$\,2.71} & \textbf{73.99\,$\pm$\,2.67} & \textbf{91.18\,$\pm$\,9.02} & \textbf{92.31\,$\pm$\,7.86} \\
TFMix~\cite{tfmix2025} & \underline{68.95\,$\pm$\,1.60} & \underline{69.69\,$\pm$\,1.60} & \underline{68.26\,$\pm$\,1.68} & \underline{68.48\,$\pm$\,1.93} & \underline{89.54\,$\pm$\,8.40} & \underline{90.53\,$\pm$\,7.39} \\
Mixup~\cite{mixup2018} & 66.00\,$\pm$\,1.87 & 66.69\,$\pm$\,1.58 & 62.49\,$\pm$\,2.36 & 62.64\,$\pm$\,2.48 & 87.73\,$\pm$\,8.09 & 88.77\,$\pm$\,7.40 \\
VREx~\cite{vrex2021} & 65.84\,$\pm$\,4.55 & 66.14\,$\pm$\,4.57 & 53.57\,$\pm$\,3.27 & 53.59\,$\pm$\,2.95 & 77.98\,$\pm$\,10.39 & 81.52\,$\pm$\,8.11 \\
MSCAN-SDG~\cite{shortcut2025} & 65.46\,$\pm$\,4.96 & 66.46\,$\pm$\,6.01 & 55.79\,$\pm$\,2.70 & 56.07\,$\pm$\,2.93 & 78.28\,$\pm$\,13.63 & 81.84\,$\pm$\,11.12 \\
IRM~\cite{irm2019} & 58.06\,$\pm$\,3.13 & 58.47\,$\pm$\,2.92 & 49.47\,$\pm$\,5.11 & 49.82\,$\pm$\,4.40 & 72.23\,$\pm$\,9.52 & 76.20\,$\pm$\,6.95 \\
MLDG~\cite{mldg2018} & 54.11\,$\pm$\,5.35 & 54.27\,$\pm$\,5.03 & 46.62\,$\pm$\,4.74 & 46.59\,$\pm$\,4.22 & 77.29\,$\pm$\,9.80 & 80.97\,$\pm$\,7.48 \\
DANN~\cite{dann2015} & 52.35\,$\pm$\,4.57 & 52.60\,$\pm$\,4.30 & 44.16\,$\pm$\,3.24 & 44.24\,$\pm$\,2.77 & 75.03\,$\pm$\,10.66 & 78.74\,$\pm$\,8.64 \\
GroupDRO~\cite{groupdro2020} & 51.57\,$\pm$\,5.48 & 51.75\,$\pm$\,5.22 & 43.25\,$\pm$\,4.96 & 43.25\,$\pm$\,4.60 & 78.14\,$\pm$\,10.10 & 81.73\,$\pm$\,7.54 \\
ERM~\cite{cvnn2021,domainbed2021} & 51.46\,$\pm$\,5.24 & 51.61\,$\pm$\,5.04 & 42.81\,$\pm$\,3.95 & 42.81\,$\pm$\,3.44 & 78.28\,$\pm$\,10.33 & 81.76\,$\pm$\,7.93 \\
MMD~\cite{dan2015} & 51.42\,$\pm$\,4.74 & 51.57\,$\pm$\,4.45 & 43.40\,$\pm$\,4.12 & 43.45\,$\pm$\,3.63 & 77.44\,$\pm$\,10.78 & 80.91\,$\pm$\,8.42 \\
RSC~\cite{rsc2020} & 51.37\,$\pm$\,5.21 & 51.57\,$\pm$\,4.84 & 42.91\,$\pm$\,3.99 & 42.88\,$\pm$\,3.50 & 78.77\,$\pm$\,10.39 & 82.06\,$\pm$\,8.41 \\
FAN-IB~\cite{ib_rff2026} & 50.58\,$\pm$\,2.68 & 52.17\,$\pm$\,2.28 & 55.17\,$\pm$\,5.78 & 56.55\,$\pm$\,5.13 & 71.71\,$\pm$\,15.39 & 75.45\,$\pm$\,12.69 \\
MixStyle~\cite{mixstyle2021} & 48.96\,$\pm$\,4.84 & 49.03\,$\pm$\,4.50 & 43.44\,$\pm$\,3.44 & 43.16\,$\pm$\,3.01 & 84.32\,$\pm$\,9.40 & 86.08\,$\pm$\,7.93 \\
CORAL~\cite{coral2016} & 48.69\,$\pm$\,4.32 & 48.80\,$\pm$\,4.01 & 41.56\,$\pm$\,4.25 & 41.42\,$\pm$\,3.85 & 80.26\,$\pm$\,10.49 & 83.44\,$\pm$\,8.18 \\
MSCAN~\cite{shortcut2025} & 46.20\,$\pm$\,4.28 & 46.84\,$\pm$\,3.91 & 36.56\,$\pm$\,4.30 & 36.91\,$\pm$\,4.26 & 81.85\,$\pm$\,14.91 & 85.13\,$\pm$\,11.37 \\
CVTSLA-IQ~\cite{p3mc2025,tslanet2024} & 39.14\,$\pm$\,3.06 & 39.87\,$\pm$\,3.71 & 34.00\,$\pm$\,4.45 & 34.47\,$\pm$\,4.15 & 69.07\,$\pm$\,16.44 & 73.60\,$\pm$\,14.20 \\
WiSig-CNN~\cite{wisig2022} & 34.80\,$\pm$\,1.45 & 36.25\,$\pm$\,1.30 & 39.11\,$\pm$\,2.66 & 40.18\,$\pm$\,1.98 & 39.82\,$\pm$\,12.64 & 43.38\,$\pm$\,11.89 \\
RF-DNA-MDA~\cite{rfdna2019} & 29.39\,$\pm$\,3.47 & 29.03\,$\pm$\,3.44 & 27.36\,$\pm$\,2.96 & 27.23\,$\pm$\,3.00 & 71.94\,$\pm$\,16.20 & 75.06\,$\pm$\,15.73 \\
RF-DNA-SVM~\cite{rfdna2019} & 28.98\,$\pm$\,2.37 & 28.39\,$\pm$\,2.14 & 24.37\,$\pm$\,6.35 & 24.02\,$\pm$\,6.55 & 64.72\,$\pm$\,18.58 & 69.52\,$\pm$\,15.35 \\
PCA-RF~\cite{pca_rf2025} & 17.35\,$\pm$\,4.18 & 17.73\,$\pm$\,4.11 & 15.00\,$\pm$\,1.14 & 15.64\,$\pm$\,1.32 & 43.94\,$\pm$\,14.05 & 48.75\,$\pm$\,14.85 \\
\bottomrule
\end{tabular}
\end{adjustbox}
\end{table*}

\begin{figure*}[t]
\centering
\panel{.314}{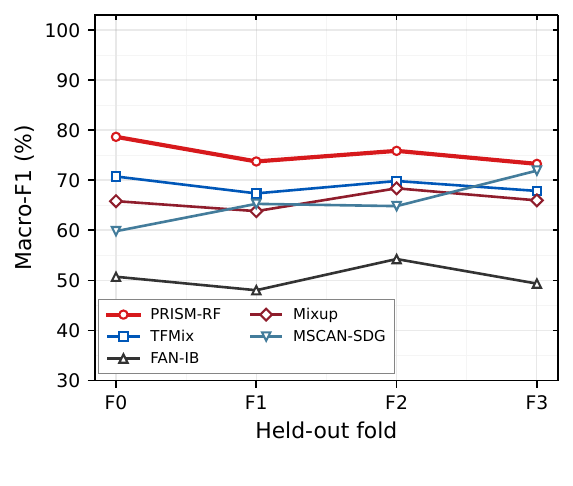}{(a) Joint receiver/date}\hfill
\panel{.314}{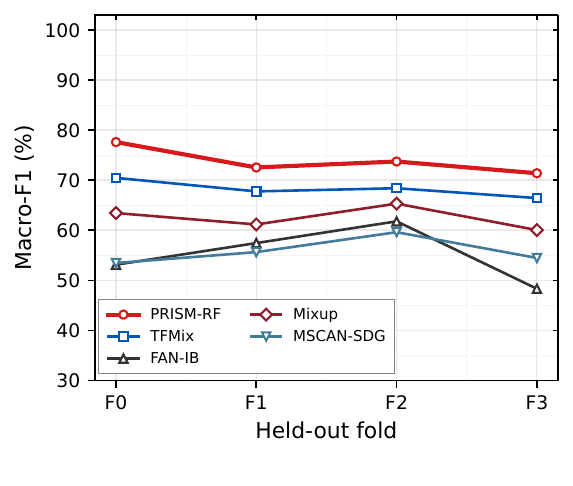}{(b) Cross receiver}\hfill
\panel{.314}{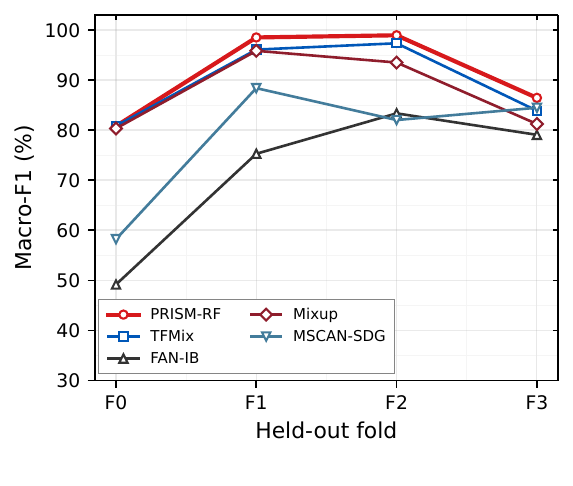}{(c) Cross date}
\caption{Clean macro-F1 across the four held-out folds for PRISM-RF and representative baseline configurations.}
\label{fig:folds}
\end{figure*}

\begin{table}[t]
\centering\footnotesize
\caption{Architectural component ablations in clean macro-F1 percent. Bold and underline mark the top two results per column.}
\label{tab:components}
\setlength{\tabcolsep}{3.4pt}\renewcommand{\arraystretch}{0.98}
\begin{adjustbox}{max width=\linewidth}
\begin{tabular}{lrrr}
\toprule
Configuration & Joint F1 & Rec.\ F1 & Date F1 \\
\midrule
PRISM-RF & \textbf{75.38\,$\pm$\,2.46} & \textbf{73.82\,$\pm$\,2.71} & \textbf{91.18\,$\pm$\,9.02} \\
Without PDR & 73.94\,$\pm$\,2.20 & 72.26\,$\pm$\,2.50 & 89.83\,$\pm$\,6.92 \\
Raw-delay residual & \underline{74.51\,$\pm$\,2.63} & \underline{72.91\,$\pm$\,2.41} & \underline{90.24\,$\pm$\,7.30} \\
\midrule
Without PDR and multi-order mixing & 69.14\,$\pm$\,2.64 & 67.57\,$\pm$\,1.67 & 88.95\,$\pm$\,8.40 \\
Without PDR, additive interaction & 70.32\,$\pm$\,2.38 & 69.25\,$\pm$\,2.46 & 89.46\,$\pm$\,7.18 \\
\bottomrule
\end{tabular}
\end{adjustbox}
\end{table}

\begin{table*}[t]
\centering\footnotesize
\caption{Controlled validation of PDR gating, logit bounding, lag set, Stage-2 mixing, training schedule, and standalone PDR across 60 matched runs. Upper and middle rows, including Stage-2 with TFMix, share the 60 frozen Stage-1 parent checkpoints, while the bottom three rows train from scratch for 32 epochs on identical splits and seeds. Macro-F1 and corruption columns are in percent, and lower ECE indicates better calibration.}
\label{tab:pdr_gating_exact}
\setlength{\tabcolsep}{3.8pt}\renewcommand{\arraystretch}{0.90}
\begin{adjustbox}{max width=\linewidth}
\begin{tabular}{lrrrrrrrrrr}
\toprule
\multirow{2}{*}{Configuration} & \multicolumn{3}{c}{Clean Macro-F1} & \multicolumn{3}{c}{Clean ECE} & \multicolumn{4}{c}{Cross-Date Corruption F1} \\
\cmidrule(lr){2-4}\cmidrule(lr){5-7}\cmidrule(lr){8-11}
 & Joint & Rec. & Date & Joint & Rec. & Date & 5\,dB & 0\,dB & Mask 25\% & Burst 25\% \\
\midrule
PRISM-RF, default $g(X)$, $B_{\max}{=}4$, $\mathcal{K}{=}\{1,2,4,8\}$ & \textbf{75.38\,$\pm$\,2.46} & \textbf{73.82\,$\pm$\,2.71} & \textbf{91.18\,$\pm$\,9.02} & \textbf{0.099} & \textbf{0.089} & \textbf{0.096} & \textbf{85.33} & \textbf{52.04} & \textbf{85.34} & \textbf{78.49} \\
Without PDR, frozen Stage-1 parent & 73.94\,$\pm$\,2.20 & 72.26\,$\pm$\,2.50 & 89.83\,$\pm$\,6.92 & 0.138 & 0.129 & 0.186 & 78.48 & 42.25 & 79.76 & 71.05 \\
Matched raw-delay residual, $g(X)$, $B_{\max}{=}4$ & 74.51\,$\pm$\,2.63 & 72.91\,$\pm$\,2.41 & 90.24\,$\pm$\,7.30 & 0.112 & 0.103 & 0.135 & 81.75 & 47.78 & 81.37 & 71.85 \\
\midrule
Fixed static gate, $g\equiv 0.5$, $B_{\max}{=}4$ & 74.62\,$\pm$\,2.51 & 72.98\,$\pm$\,2.64 & 90.64\,$\pm$\,8.49 & 0.121 & 0.108 & 0.118 & 83.42 & 49.18 & 83.86 & 76.25 \\
Unit gate, $g\equiv 1.0$, $B_{\max}{=}4$ & 74.18\,$\pm$\,2.68 & 72.46\,$\pm$\,2.82 & \underline{90.96\,$\pm$\,8.32} & 0.128 & 0.116 & \underline{0.105} & \underline{84.95} & \underline{51.62} & \underline{84.89} & \underline{78.14} \\
Learned scalar gate, $g=\sigma(w_0)$, $B_{\max}{=}4$ & 74.76\,$\pm$\,2.49 & 73.14\,$\pm$\,2.66 & 90.82\,$\pm$\,8.70 & 0.119 & 0.104 & 0.112 & 83.91 & 50.10 & 84.17 & 76.96 \\
Unbounded residual, $\delta=g(X)r(X)$ & 74.84\,$\pm$\,2.62 & 73.21\,$\pm$\,2.84 & 90.74\,$\pm$\,8.81 & 0.115 & 0.102 & 0.114 & 83.74 & 48.63 & 83.58 & 75.79 \\
Tight residual bound, $B_{\max}{=}1$, $\mathcal{K}{=}\{1,2,4,8\}$ & \underline{74.92\,$\pm$\,2.38} & \underline{73.36\,$\pm$\,2.58} & 90.68\,$\pm$\,8.63 & \underline{0.106} & \underline{0.095} & 0.109 & 83.60 & 48.94 & 83.97 & 76.41 \\
Single-lag PDR, $\mathcal{K}{=}\{1\}$, $B_{\max}{=}4$ & 74.48\,$\pm$\,2.49 & 72.88\,$\pm$\,2.57 & 90.36\,$\pm$\,7.62 & 0.108 & 0.096 & 0.112 & 81.15 & 43.82 & 78.93 & 73.13 \\
Stage-2 with TFMix, 8 epochs & 74.69\,$\pm$\,2.44 & 73.11\,$\pm$\,2.56 & 90.37\,$\pm$\,7.64 & 0.124 & 0.111 & 0.179 & 79.84 & 43.62 & 80.48 & 72.18 \\
\midrule
Joint one-stage training, 32 epochs & 74.12\,$\pm$\,2.36 & 72.54\,$\pm$\,2.62 & 89.96\,$\pm$\,7.80 & 0.126 & 0.114 & 0.198 & 81.42 & 45.59 & 81.39 & 73.66 \\
Standalone PDR, clean source, 32 epochs & 26.80\,$\pm$\,4.41 & 24.85\,$\pm$\,5.30 & 78.47\,$\pm$\,13.29 & 0.279 & 0.350 & 0.140 & 70.31 & 42.00 & 66.08 & 70.05 \\
Standalone PDR, augmented source, 32 epochs & 30.71\,$\pm$\,3.48 & 30.49\,$\pm$\,5.97 & 80.20\,$\pm$\,12.90 & 0.184 & 0.192 & 0.162 & 74.93 & 32.65 & 71.17 & 63.45 \\
\bottomrule
\end{tabular}
\end{adjustbox}
\end{table*}

\begin{figure*}[t]
\centering
\newpanel{.316}{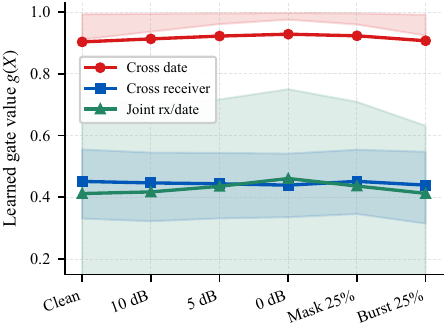}{(a) Learned gate $g(X)$ across conditions}\hfill
\newpanel{.316}{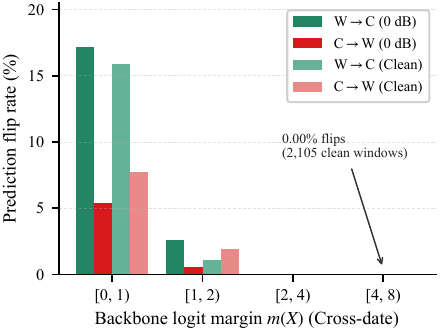}{(b) Margin-stratified flips}\hfill
\newpanel{.316}{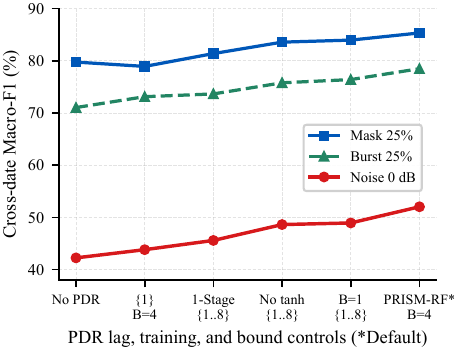}{(c) Lag, training, and bound controls}
\caption{Diagnostic validation of the gated PDR mechanism across 60 matched runs: (a) mean and interquartile range of learned gate values $g(X)$ on the deterministic 640-window per fold subset; (b) cross-date sample-level prediction flip rates stratified by backbone logit margin $m(X)$; and (c) cross-date corruption macro-F1 across lag, training, and bound controls from Table~\ref{tab:pdr_gating_exact}.}
\label{fig:gate_flips}
\end{figure*}

\begin{figure*}[t]
\centering
\panel{.314}{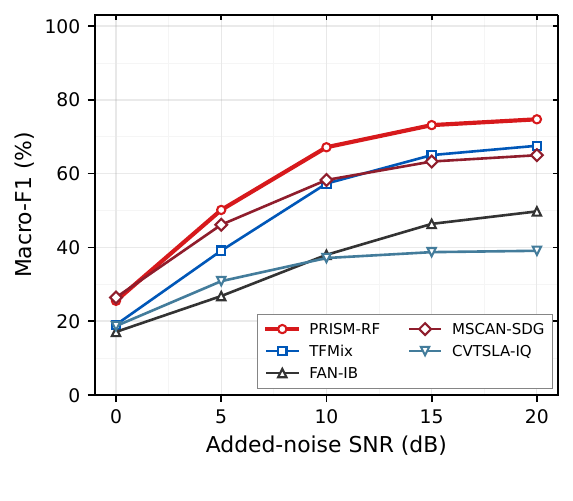}{(a) Joint receiver/date}\hfill
\panel{.314}{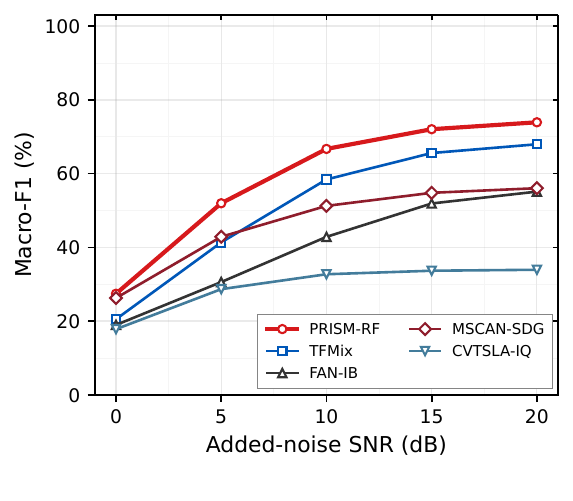}{(b) Cross receiver}\hfill
\panel{.314}{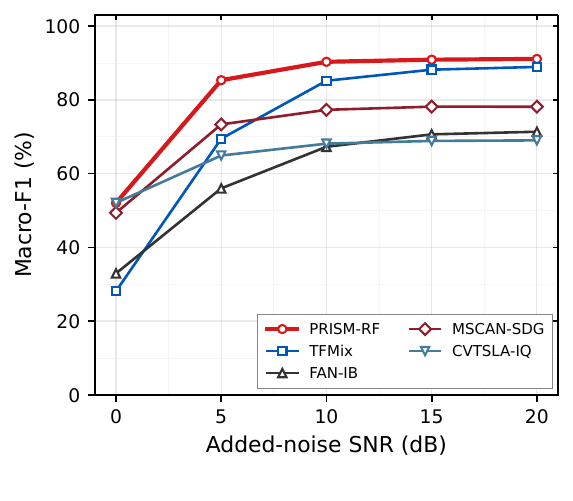}{(c) Cross date}
\caption{Macro-F1 across added white Gaussian noise levels defined relative to observed window power.}
\label{fig:noise}
\end{figure*}

\begin{figure*}[t]
\centering
\panel{.314}{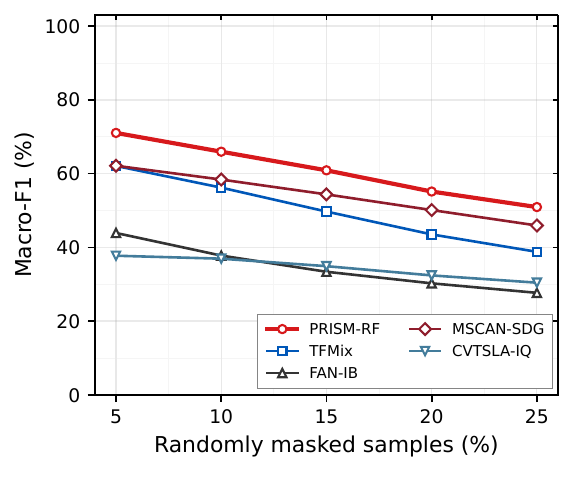}{(a) Joint receiver/date}\hfill
\panel{.314}{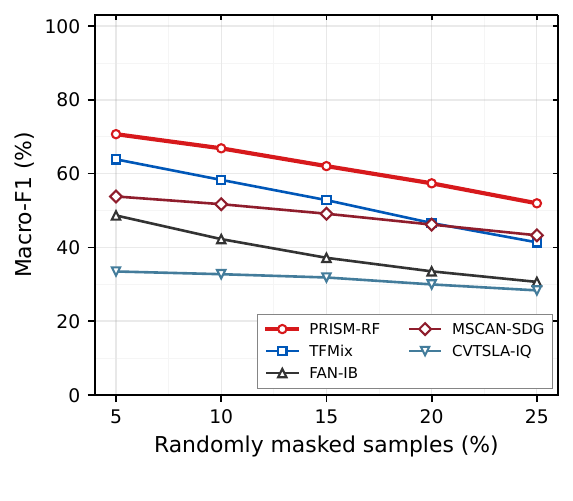}{(b) Cross receiver}\hfill
\panel{.314}{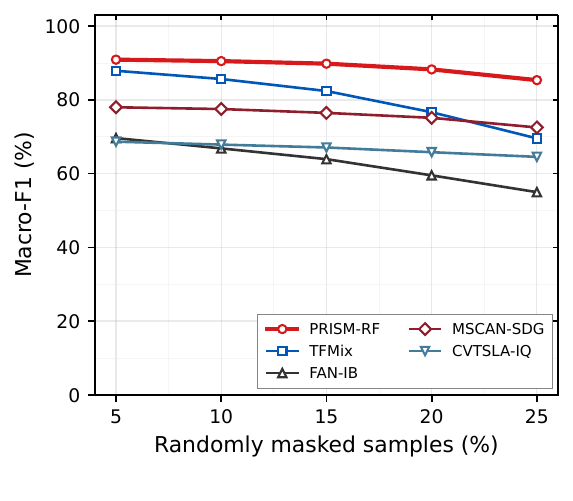}{(c) Cross date}
\caption{Macro-F1 under random IQ sample zeroing across increasing masking fractions.}
\label{fig:random}
\end{figure*}

\subsection{Optimization, Budget Controls, and Baselines}
Stage-1 backbones and neural baselines train with AdamW at learning rate $10^{-3}$, weight decay $10^{-4}$, gradient-norm clipping at $5$, training batch size $256$, and evaluation batch size $512$ for up to $32$ epochs, using three linear warmup epochs, cosine decay to $2\%$ of peak learning rate, and early stopping after epoch $16$ with patience $8$. Source domains occupy equal slots per minibatch up to four domains, and checkpoints are selected solely by source-validation macro-F1~\cite{domainbed2021} with validation negative log-likelihood breaking ties. Stage~2 optimizes the $13{,}611$ residual and gate parameters at learning rate $2\times10^{-3}$ for up to $8$ epochs from the frozen Stage-1 checkpoint. To evaluate performance under matched optimization budgets in Section~\ref{sec:cfo_budget_results}, default $32{+}8$-epoch PRISM-RF is compared against an equal-cap $24{+}8$-epoch schedule and $40$-epoch schedules with minimum $20$ epochs for TFMix and the standalone IQ backbone. All runs execute in PyTorch~2.8.0 on an NVIDIA GeForce RTX 5060~Ti GPU across five recorded seeds per fold.

Twenty baseline configurations share these exact splits. RF-DNA-MDA and RF-DNA-SVM extract 108 subregion moments of amplitude, unwrapped phase, and instantaneous frequency~\cite{rfdna2019} paired with shrinkage linear discriminant analysis or a radial-basis-function support vector machine, while PCA-RF combines eleven waveform statistics, principal component analysis, and a 150-tree random forest~\cite{pca_rf2025}. ERM, Mixup, TFMix, MLDG, CORAL, DANN, MMD, GroupDRO, VREx, IRM, MixStyle, and RSC share the six-stage 64-complex-channel network of~\cite{cvnn2021,tfmix2025}. WiSig-CNN uses the 256-sample topology of~\cite{wisig2022}, MSCAN and MSCAN-SDG evaluate the six-block multi-scale attention network without and with shortcut-suppression augmentation and contrastive objectives~\cite{shortcut2025}, FAN-IB applies 16-epoch cross-entropy pretraining followed by 16-epoch kernel information-bottleneck finetuning~\cite{ib_rff2026}, and CVTSLA-IQ adapts the complex-patch spectral-interactive blocks of~\cite{tslanet2024,p3mc2025}. Several baselines are implemented as protocol-unified adaptations so that every method operates on identical source-only data without external pretraining or target-domain exposure: PCA-RF omits pulse-level preprocessing and open-set rejection for fixed-window closed-set classification, MSCAN-SDG replaces CPU cubic-spline warping with GPU monotone linear time-warping to support multi-source minibatches alongside its label-contrastive and style-adversarial losses, FAN-IB computes its kernel objective on 64-sample sub-batches, and CVTSLA-IQ trains end to end from scratch under standard cross-entropy in place of the multi-stage self-supervised pretraining and episodic few-shot pipeline of~\cite{p3mc2025}. Table~\ref{tab:main} therefore measures head-to-head generalization under a unified supervised source-only protocol rather than unmodified reproduction of heterogeneous multi-stage or few-shot pipelines.

\subsection{Perturbations, Diagnostics, and Statistical Evaluation}
Waveform robustness is evaluated on a deterministic subset of $64$ test windows per class, totaling $640$ windows per fold across all $12$ folds under shared noise and mask realizations: clean subset, additive white Gaussian noise at $20, 15, 10, 5,$ and $0\text{~dB}$ relative to observed window power, random IQ sample zeroing at $5\%$ through $25\%$, contiguous burst zeroing at $10\%, 20\%,$ and $25\%$, constant $\pi/4$ phase rotation, and CFOs spanning $0.0005$ to $0.005$ cycles per sample. Macro-F1 is defined over per-class true positives, false positives, and false negatives as
\begin{equation}
 F_{\mathrm{macro}}=\frac{1}{C}\sum_{c=1}^{C}
 \frac{2\operatorname{TP}_c}{2\operatorname{TP}_c+\operatorname{FP}_c+\operatorname{FN}_c},
\end{equation}
and five run scores $F_{mfs}$ per fold are averaged before computing the mean and sample standard deviation across the four held-out fold means:
\begin{equation}
 \bar F_{mf}=\frac{1}{5}\sum_{s=1}^{5}F_{mfs},\qquad
 \bar F_m=\frac{1}{4}\sum_{f=0}^{3}\bar F_{mf}.
\end{equation}
Expected calibration error (ECE) uses fifteen equal-width confidence bins, and row-normalized confusion matrices pool predictions across all four folds and five recorded runs. Output-simplex geometry and penultimate latent clustering are illustrated on a fixed 800-window subset of joint-F0 at 80 windows per class using the smallest-seed recorded model per method, applying two-dimensional t-SNE~\cite{tsne2008} with perplexity 30, principal-component initialization, random state zero, and 800 iterations alongside Euclidean Silhouette scoring. Statistical reporting explicitly separates optimization-seed variability from across-domain variability while accounting for partition dependence. Within each fold, the five runs share identical training, validation, and test partitions, so run-level two-sided paired Student's $t$-tests and $10{,}000$-resample paired bootstrap $95\%$ confidence intervals over $n=20$ per-protocol or $n=60$ pooled run pairs quantify sensitivity to random initialization and minibatch ordering on fixed splits rather than independent observations of domain generalization. Across folds, Table~\ref{tab:main} through Table~\ref{tab:cfo_budget} report the mean and sample standard deviation over the four fold means $\bar F_{mf}$ per protocol, and two-sided Wilcoxon signed-rank tests average the five seeds per fold beforehand over $n=12$ fold means; because folds within each protocol share partially overlapping source-training pools and all three protocols draw from the same WiSig capture campaign, fold-level tests summarize consistency across the twelve benchmark holdouts rather than twelve statistically independent datasets.

\section{Experimental Results and Analysis}
\label{sec:results}

\subsection{Clean Identification and Fold-Level Comparisons}
Table~\ref{tab:main} and Fig.~\ref{fig:folds} summarize clean cross-domain emitter identification across all twenty-one configurations. Across the entire benchmark, unseen receiver hardware induces a substantially harsher distribution shift than multi-day temporal drift on a fixed receiver. Every method in Table~\ref{tab:main} scores higher under cross-date testing than under cross-receiver testing, while handcrafted RF-DNA and PCA classifiers as well as the shallow WiSig-CNN remain below 40\% macro-F1 when receiver front ends change. Physically, an unseen monitoring receiver introduces distinct low-noise-amplifier nonlinearity, local-oscillator phase offset, quadrature skew, and anti-aliasing filter group delay that overlap in signal space with transmitter-side impairments, whereas cross-date evaluation holds the measurement front end constant.

Generic marginal feature-alignment objectives provide limited protection against receiver-specific shortcuts. ERM, CORAL, MMD, DANN, GroupDRO, and RSC remain clustered between 41.56\% and 44.16\% macro-F1 under cross-receiver shift, showing that matching coarse feature moments across a finite set of source receivers fails to prevent front-end overfitting. Perturbing waveform and spectral structure directly proves far more effective: Mixup reaches 62.49\%, MSCAN-SDG reaches 55.79\%, and TFMix reaches 68.26\%, establishing TFMix as the strongest baseline across all three clean protocols at 68.95\%, 68.26\%, and 89.54\% macro-F1.

PRISM-RF achieves the highest identification performance across every protocol, reaching 75.38\%, 73.82\%, and 91.18\% macro-F1 alongside 75.94\%, 73.99\%, and 92.31\% accuracy. These scores surpass TFMix by 6.43, 5.56, and 1.64 percentage points and Mixup by 9.38, 11.33, and 3.45 points. Because Stage~1 of PRISM-RF and TFMix share the identical source sampler and time-frequency augmentation pipeline, this margin stems directly from the multi-scale multiplicative backbone and gated phase-differential residual. Across individual folds in Fig.~\ref{fig:folds}, PRISM-RF outperforms TFMix on all eight receiver-related holdouts by 5.41 to 7.92 points on joint folds F0 through F3 and by 4.78 to 7.16 points on cross-receiver folds F0 through F3, while matching TFMix on cross-date F0 at 80.81\% versus 80.83\% and leading by 1.60 to 2.57 points on F1 through F3.

\subsection{Backbone, Phase-Residual, and Gated-Fusion Validation}
Table~\ref{tab:components} isolates the architectural components of the primary backbone and residual branch. Prior to Stage-2 refinement, \emph{Without PDR} attains 73.94\%, 72.26\%, and 89.83\% macro-F1, exceeding TFMix by 4.99, 4.00, and 0.29 percentage points under identical source augmentation. Replacing multi-order dilated mixing with a single kernel-seven depthwise convolution lowers macro-F1 by 4.80, 4.69, and 0.88 points to 69.14\%, 67.57\%, and 88.95\%, while substituting parameter-matched addition for multiplicative interaction reduces scores by 3.62, 3.01, and 0.37 points to 70.32\%, 69.25\%, and 89.46\%. Attaching the gated PDR branch lifts clean performance to 75.38\%, 73.82\%, and 91.18\%, outperforming \emph{Without PDR} by 1.44, 1.56, and 1.35 points and \emph{Raw-delay residual} at 74.51\%, 72.91\%, and 90.24\% by 0.87, 0.91, and 0.94 points.

\begin{figure*}[t]
\centering
\newpanel{.316}{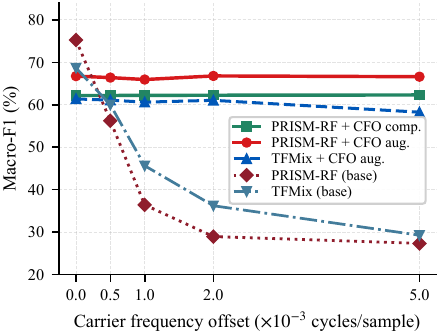}{(a) Joint receiver/date}\hfill
\newpanel{.316}{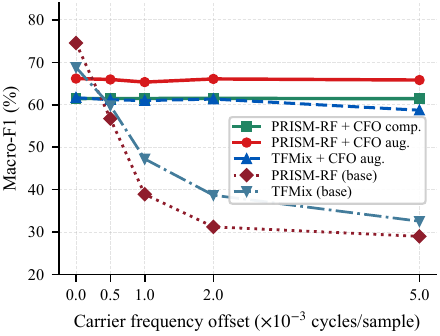}{(b) Cross receiver}\hfill
\newpanel{.316}{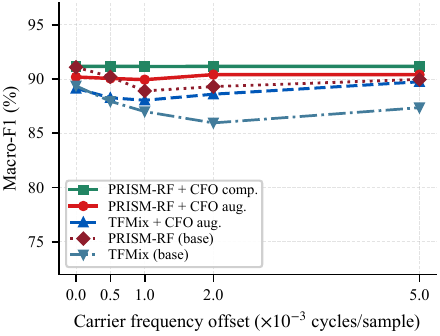}{(c) Cross date}
\caption{Macro-F1 across injected carrier frequency offsets $\nu\in[0,5.0\times 10^{-3}]$ cycles per sample comparing unmitigated baselines against CFO augmentation and blind periodic-preamble CFO compensation.}
\label{fig:cfo}
\end{figure*}

\begin{table}[t]
\centering\footnotesize
\caption{Cross-date macro-F1 in percent under severe noise and sample masking. Bold and underline mark the top two results per row.}
\label{tab:pdrkey}
\setlength{\tabcolsep}{3.0pt}\renewcommand{\arraystretch}{0.98}
\begin{adjustbox}{max width=\linewidth}
\begin{tabular}{lrrrrr}
\toprule
Condition & PRISM-RF & TFMix & FAN-IB & CVTSLA-IQ & MSCAN-SDG \\
\midrule
Noise 5\,dB & \textbf{85.33} & 69.46 & 56.00 & 64.90 & \underline{73.34} \\
Noise 0\,dB & \underline{52.04} & 28.13 & 32.94 & \textbf{52.07} & 49.36 \\
Random mask 25\% & \textbf{85.34} & 69.55 & 54.98 & 64.54 & \underline{72.51} \\
Contiguous mask 25\% & \underline{78.49} & 54.84 & 54.36 & 67.49 & \textbf{78.67} \\
\bottomrule
\end{tabular}
\end{adjustbox}
\end{table}

\begin{table*}[t]
\centering\footnotesize
\caption{CFO mitigation on the 640-window per fold perturbation subset in Part A and training-budget controls on the full clean test set plus cross-date stress conditions in Part B. Values report macro-F1 in percent, with bold and underline marking the top two results per block.}
\label{tab:cfo_budget}
\setlength{\tabcolsep}{4.2pt}\renewcommand{\arraystretch}{0.93}
\begin{adjustbox}{max width=\linewidth}
\begin{tabular}{lrrrrrrrrr}
\toprule
\multirow{2}{*}{Part A: CFO Mitigation} & \multicolumn{3}{c}{Joint F1} & \multicolumn{3}{c}{Receiver F1} & \multicolumn{3}{c}{Date F1} \\
\cmidrule(lr){2-4}\cmidrule(lr){5-7}\cmidrule(lr){8-10}
 & $\nu{=}0$ & $\nu{=}0.001$ & $\nu{=}0.005$ & $\nu{=}0$ & $\nu{=}0.001$ & $\nu{=}0.005$ & $\nu{=}0$ & $\nu{=}0.001$ & $\nu{=}0.005$ \\
\midrule
PRISM-RF, unmitigated & \textbf{75.25} & 36.41 & 27.31 & \textbf{74.59} & 38.90 & 28.98 & \underline{91.09} & 88.90 & 89.96 \\
TFMix, unmitigated & \underline{68.68} & 45.63 & 29.24 & \underline{68.82} & 47.24 & 32.54 & 89.36 & 87.00 & 87.36 \\
PRISM-RF + CFO augmentation & 66.76 & \textbf{65.95} & \textbf{66.62} & 66.19 & \textbf{65.35} & \textbf{65.83} & 90.19 & \underline{89.94} & \underline{90.40} \\
PRISM-RF + blind CFO compensation, matched & 62.19 & \underline{62.22} & \underline{62.32} & 61.47 & \underline{61.49} & \underline{61.46} & \textbf{91.16} & \textbf{91.15} & \textbf{91.15} \\
PRISM-RF + blind CFO compensation, test-only & 37.89 & 37.83 & 37.82 & 40.63 & 40.57 & 40.55 & 81.13 & 81.13 & 81.12 \\
TFMix + CFO augmentation & 61.38 & 60.62 & 58.26 & 61.67 & 60.99 & 58.72 & 89.14 & 88.04 & 89.74 \\
\midrule
Part B: Training-Budget Control & \multicolumn{3}{c}{Joint F1} & \multicolumn{3}{c}{Receiver F1} & Date F1 & 0\,dB & Burst 25\% \\
\midrule
PRISM-RF, $32{+}8{=}40$ epoch cap & \multicolumn{3}{c}{\textbf{75.38\,$\pm$\,2.46}} & \multicolumn{3}{c}{\textbf{73.82\,$\pm$\,2.71}} & \textbf{91.18\,$\pm$\,9.02} & \textbf{52.04} & \textbf{78.49} \\
PRISM-RF, $24{+}8{=}32$ epoch cap & \multicolumn{3}{c}{\underline{74.86\,$\pm$\,2.52}} & \multicolumn{3}{c}{\underline{73.31\,$\pm$\,2.68}} & \underline{90.94\,$\pm$\,8.60} & \underline{51.47} & \underline{78.12} \\
Standalone IQ backbone, 32 epoch cap & \multicolumn{3}{c}{73.94\,$\pm$\,2.20} & \multicolumn{3}{c}{72.26\,$\pm$\,2.50} & 89.83\,$\pm$\,6.92 & 42.25 & 71.05 \\
Standalone IQ backbone, 40 epoch cap & \multicolumn{3}{c}{73.81\,$\pm$\,2.34} & \multicolumn{3}{c}{72.16\,$\pm$\,2.61} & 89.42\,$\pm$\,7.74 & 40.86 & 70.38 \\
TFMix, 32 epoch cap & \multicolumn{3}{c}{68.95\,$\pm$\,1.60} & \multicolumn{3}{c}{68.26\,$\pm$\,1.68} & 89.54\,$\pm$\,8.40 & 28.13 & 54.84 \\
TFMix, 40 epoch cap & \multicolumn{3}{c}{69.24\,$\pm$\,1.52} & \multicolumn{3}{c}{68.39\,$\pm$\,2.43} & 89.12\,$\pm$\,10.44 & 27.41 & 52.51 \\
\bottomrule
\end{tabular}
\end{adjustbox}
\end{table*}

\begin{figure*}[t]
\centering
\panel{.314}{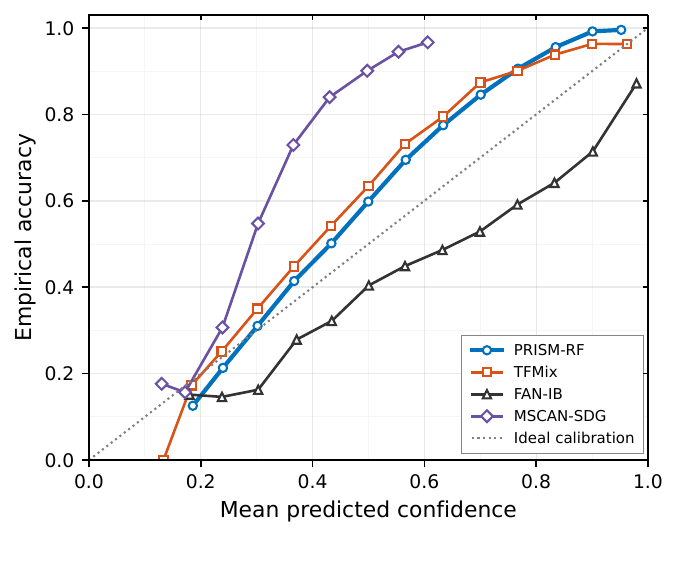}{(a) Joint receiver/date}\hfill
\panel{.314}{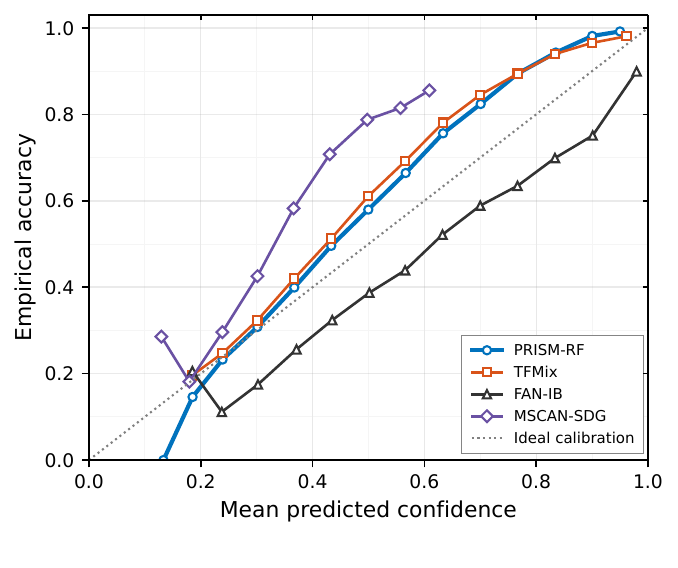}{(b) Cross receiver}\hfill
\panel{.314}{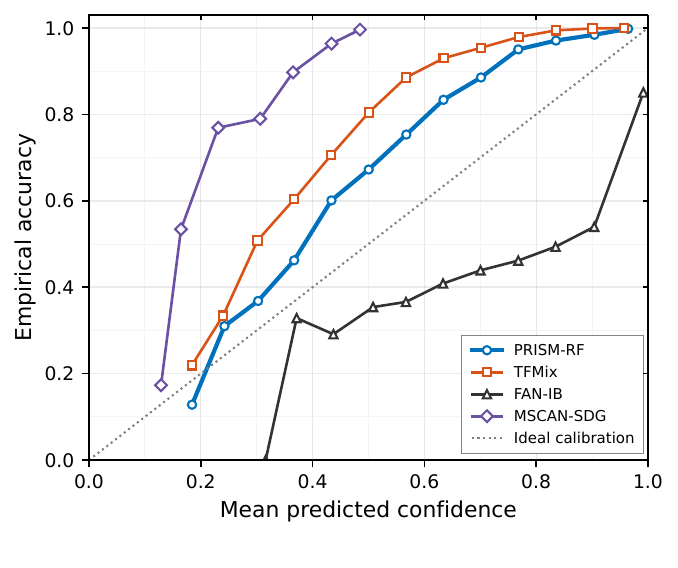}{(c) Cross date}
\caption{Reliability diagrams for clean predictions pooled across runs and folds over fifteen equal-width confidence bins.}
\label{fig:calibration}
\end{figure*}

\begin{figure*}[t]
\centering
\panel{.314}{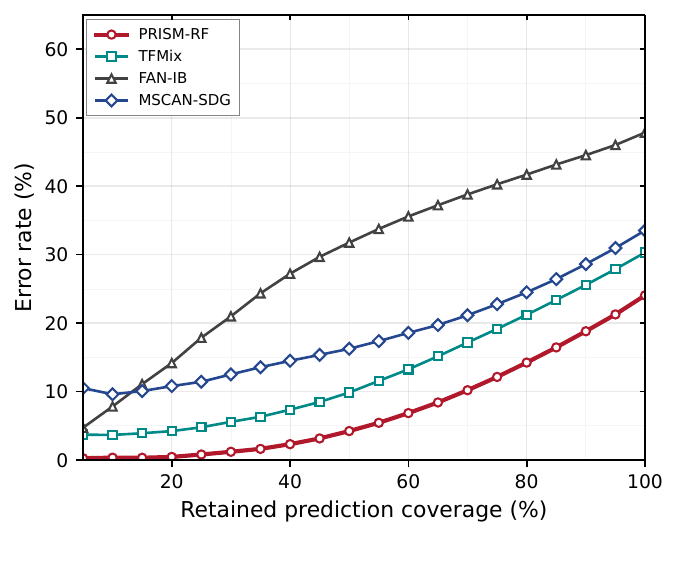}{(a) Joint receiver/date}\hfill
\panel{.314}{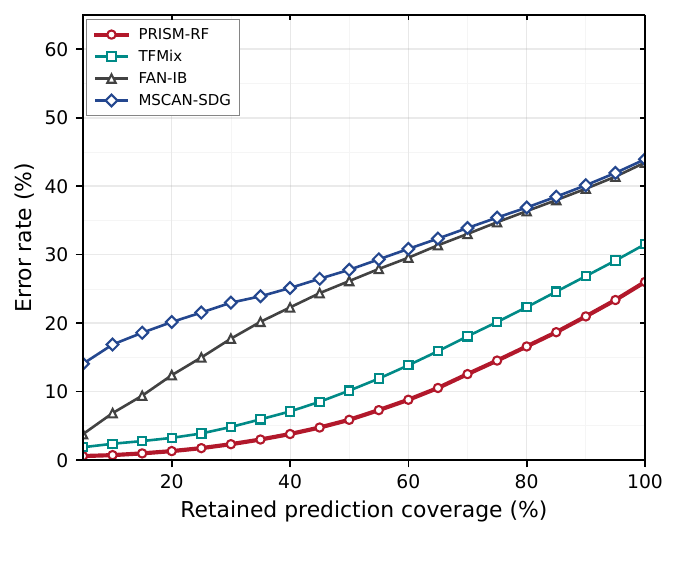}{(b) Cross receiver}\hfill
\panel{.314}{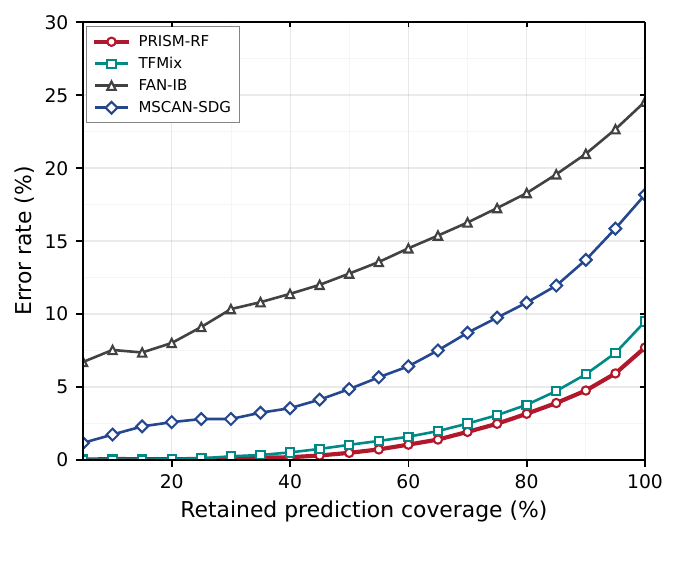}{(c) Cross date}
\caption{Selective classification error rate versus confidence-ranked prediction coverage across the three domain-shift protocols.}
\label{fig:risk}
\end{figure*}

\begin{figure*}[t]
\centering
\includegraphics[width=.73\textwidth]{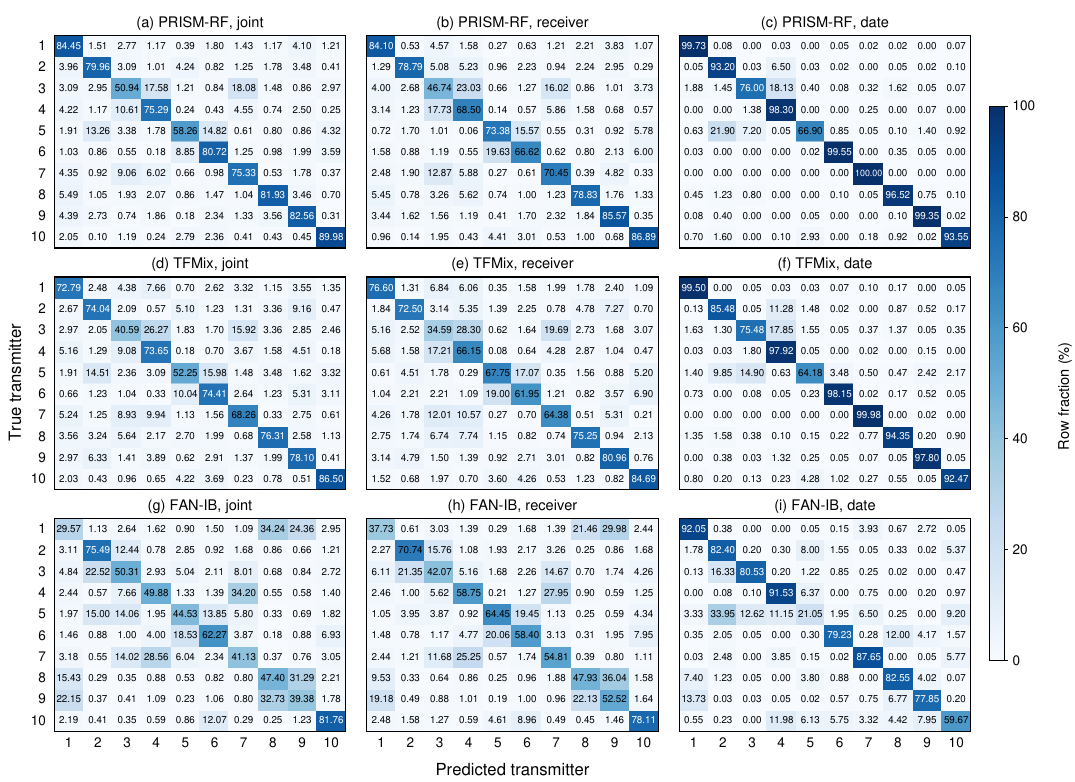}
\caption{Row-normalized pooled confusion matrices for PRISM-RF, TFMix, and FAN-IB across joint, cross-receiver, and cross-date shifts.}
\label{fig:confusion}
\end{figure*}

\begin{figure*}[t]
\centering
\includegraphics[width=.74\textwidth]{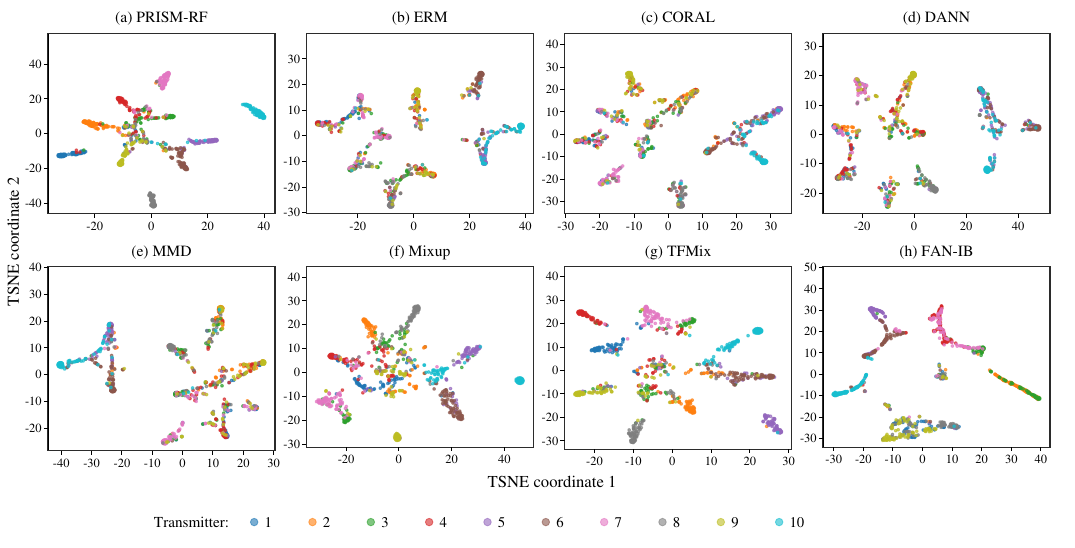}
\caption{Two-dimensional t-SNE projections of ten-class softmax output probability vectors on 800 joint-F0 test windows.}
\label{fig:outputspace}
\end{figure*}

Table~\ref{tab:pdr_gating_exact} and Fig.~\ref{fig:gate_flips} examine the complementarity of the differential pathway, adaptive gating, logit bounding, and two-stage optimization across all 60 matched runs. Standalone PDR classifiers achieve 78.47\% and 80.20\% macro-F1 on single-receiver cross-date holdouts, confirming genuine emitter discriminability when front-end hardware is fixed, yet drop to 26.80\% and 30.71\% on joint shift and 24.85\% and 30.49\% on cross-receiver shift with matched-seed paired $t$-test $p<10^{-19}$ over $n=20$ runs and elevated multi-receiver ECE between 0.184 and 0.350. When coupled as a bounded residual onto the frozen Stage-1 parent checkpoints, the PDR pathway raises clean macro-F1 across all three protocols with a pooled $n=60$ run-pair mean gain of $+1.45$ percentage points, a run-pair $95\%$ bootstrap confidence interval of $[+1.05,+1.85]$, matched-seed paired $t$-test $p<10^{-8}$, and fold-mean Wilcoxon $p<0.01$ across the $n=12$ benchmark holdouts; per-protocol $n=20$ matched-seed paired $t$-tests yield $p<0.001$ on joint shift with run-pair $95\%$ confidence interval $[+1.02,+1.86]$, $p<0.001$ on cross-receiver shift with interval $[+1.11,+2.01]$, and $p<0.01$ on cross-date shift with interval $[+0.46,+2.24]$. Gated fusion simultaneously lowers clean ECE from 0.138, 0.129, and 0.186 to 0.099, 0.089, and 0.096 with per-protocol matched-seed $p<10^{-5}$, pooled run-pair $95\%$ confidence interval $[-0.066,-0.047]$, and fold-mean Wilcoxon $p<0.01$. Under cross-date corruptions over $n=20$ matched-seed runs, PRISM-RF improves over \emph{Without PDR} by 6.85 points at 5~dB noise, by 9.79 points at 0~dB noise with run-pair $95\%$ confidence interval $[+7.34,+12.24]$ and $p<10^{-6}$, by 5.58 points under 25\% random masking, and by 7.44 points under 25\% contiguous burst masking with run-pair $95\%$ confidence interval $[+5.75,+9.13]$ and $p<10^{-6}$, surpassing \emph{Matched raw-delay residual} by 4.26 points at 0~dB and 6.64 points under burst masking.

Feature-conditioned gating outperforms input-independent alternatives across unseen receivers. Substituting static gates $g\equiv 0.5$ or $g\equiv 1.0$ or a learned global scalar $g=\sigma(w_0)$ reduces clean macro-F1 by 0.62 to 1.20 points on joint shift and by 0.68 to 1.36 points on cross-receiver shift while raising multi-receiver ECE from 0.099 to 0.119 through 0.128 on joint shift and from 0.089 to 0.104 through 0.116 on cross-receiver shift at matched-seed $p<10^{-4}$, alongside lower cross-date 0~dB and burst-masking scores. In Fig.~\ref{fig:gate_flips}(a) on the 640-window per fold subset, models trained under multi-receiver source sets learn conservative mean gates of $0.412$ on joint shift with interquartile range $[0.016,0.723]$, matching $0.414$ on the full clean test set, and $0.451$ on cross-receiver shift, whereas models trained under single-receiver cross-date splits learn a mean gate of $0.904$ on clean inputs. Because each protocol trains separate models on its respective source-domain composition, this inter-protocol gap reflects source-regime calibration during Stage~2 rather than online receiver-shift detection by a single deployed model; within a fixed trained model, input-conditioned gating still adapts per window, increasing cross-date mean $g(X)$ from $0.904$ on clean inputs to $0.929$ with median $0.994$ at 0~dB noise and outperforming per-protocol scalar gates $g=\sigma(w_0)$.

Comparing actual residual logit magnitudes $\|\delta(X)\|_\infty=\max_j|\delta_j(X)|$ against backbone top-two margins $m(X)$ further clarifies Proposition~1. Across the $488{,}000$ pooled model-window evaluations, which aggregate five seed models per fold over shared clean and perturbed test windows rather than independent signal captures, $81{,}944$ evaluations or $16.79\%$ overall, including $36.15\%$ of clean joint and $23.73\%$ of clean cross-receiver evaluations, satisfy $m(X)>8g(X)$ with zero prediction flips. Moreover, learned residuals utilize only $26.4\%$, $21.2\%$, and $32.7\%$ of the per-logit ceiling $4g(X)$ on average across clean joint, cross-receiver, and cross-date tests: mean $\|\delta(X)\|_\infty$ equals $0.44$, $0.38$, and $1.22$ with medians $0.20$, $0.23$, and $1.29$ and 95th percentiles $1.46$, $1.29$, and $1.90$, remaining well below the corresponding mean backbone margins of $1.81$, $1.84$, and $2.37$ with medians $1.70$, $1.72$, and $2.53$. Even on clean cross-date tests where $8\bar g=7.23$, the 95th-percentile two-class swing $2\|\delta(X)\|_\infty=3.81$ stays below $4$, explaining the $0.00\%$ empirical flip rate across all $2{,}105$ evaluations in $m(X)\in[4,8)$ in Fig.~\ref{fig:gate_flips}(b). Under 0~dB cross-date noise, backbone margins collapse to mean $0.67$ and median $0.51$ while $\|\delta(X)\|_\infty$ retains mean $0.97$ and median $1.02$, raising the median $\|\delta(X)\|_\infty/m(X)$ ratio from $0.49$ on clean inputs to $1.81$ at 0~dB and $0.96$ under 25\% burst masking. Consequently, flips concentrate in $m(X)\in[0,1)$: wrong-to-correct transitions outnumber correct-to-wrong transitions by $1{,}081$ to $645$ for net $+436$ or $+1.09$ accuracy points across $40{,}000$ pooled clean cross-date evaluations, rising across $12{,}800$ pooled stress evaluations to $1{,}743$ versus $542$ for net $+1{,}201$ or $+9.38$ points at 0~dB and $1{,}248$ versus $277$ for net $+971$ or $+7.59$ points under 25\% burst masking, with $1{,}312$ versus $578$ for net $+734$ or $+1.43$ points across $51{,}200$ pooled clean joint evaluations.

Table~\ref{tab:pdr_gating_exact} and Fig.~\ref{fig:gate_flips}(c) further validate the residual bound, dyadic lag set, and two-stage training schedule. Tightening $B_{\max}$ to $1$ yields competitive multi-receiver clean F1 of 74.92\% and 73.36\% and ECE of 0.106 and 0.095, yet limits cross-date 0~dB recovery to 48.94\% and burst recovery to 76.41\%, whereas removing hyperbolic-tangent bounding worsens ECE to 0.115, 0.102, and 0.114 and lowers 0~dB F1 to 48.63\%. Restricting lags to $\mathcal{K}=\{1\}$ lowers clean F1 to 74.48\%, 72.88\%, and 90.36\% and drops cross-date 0~dB, random-mask, and burst-mask F1 by 8.22, 6.41, and 5.36 points relative to $\mathcal{K}=\{1,2,4,8\}$, confirming the noise-averaging benefit of multi-span conjugate products. Joint one-stage 32-epoch training trails default two-stage training by 1.26, 1.28, and 1.22 clean F1 points with pooled $n=60$ matched-seed $p<10^{-5}$, run-pair $95\%$ confidence interval $[-1.62,-0.89]$, per-protocol $p<0.01$, and fold-mean Wilcoxon $p<0.01$, while dropping 6.45 points at 0~dB and raising cross-date ECE to 0.198. Under an identical 32-epoch cap from Part~B of Table~\ref{tab:cfo_budget}, two-stage PRISM-RF with 24 backbone and 8 residual epochs still reaches 74.86\%, 73.31\%, and 90.94\% clean macro-F1 alongside 51.47\% at 0~dB and 78.12\% under 25\% burst masking, surpassing 32-epoch joint one-stage training by 0.74, 0.77, and 0.98 clean points, 5.88 points at 0~dB, and 4.46 points under burst masking. These results support the effectiveness of the proposed two-stage training strategy under a matched epoch budget and are consistent with our motivation to avoid cross-emitter lag interference and excessive branch co-adaptation, although comparing two-stage and one-stage schedules alone does not separate lag mixing from backbone freezing and teacher anchoring. Isolating Stage-2 mixing directly on the same 60 frozen parent checkpoints, \emph{Stage-2 with TFMix, 8 epochs} in Table~\ref{tab:pdr_gating_exact} attains 74.69\%, 73.11\%, and 90.37\% clean macro-F1, recovering roughly half of the clean gap over joint one-stage training through backbone freezing while still trailing unmixed Stage-2 PRISM-RF by 0.69, 0.71, and 0.81 clean points, worsening clean ECE to 0.124, 0.111, and 0.179, and lowering cross-date 5~dB, 0~dB, random-mask, and burst-mask F1 to 79.84\%, 43.62\%, 80.48\%, and 72.18\% under mixed-emitter lag distortion and soft-label underconfidence.

\subsection{Robustness Under Noise and Sample Masking}
Figs.~\ref{fig:noise} and~\ref{fig:random} and Table~\ref{tab:pdrkey} evaluate identification under additive noise and missing samples. Under cross-date noise, PRISM-RF attains 85.33\% at 5~dB and 52.04\% at 0~dB versus 69.46\% and 28.13\% for TFMix, widening its margin to 15.87 and 23.91 percentage points. Under 25\% random and contiguous masking, PRISM-RF reaches 85.34\% and 78.49\% compared with 69.55\% and 54.84\% for TFMix. Whereas TFMix relies on sequential six-stage Cartesian convolutions whose unnormalized activations degrade under impulsive sample zeroing or low SNR, PRISM-RF bounds per-sample lag magnitude to unity via $\bar z_n\bar z^*_{n-k}/(1+|\bar z_n\bar z^*_{n-k}|)$ and aggregates surviving phase relations across spans of 1 to 8 samples. CVTSLA-IQ reaches 52.07\% at 0~dB via spectral thresholding and MSCAN-SDG reaches 78.67\% under 25\% contiguous masking via time-warping augmentation, though both exhibit substantially lower clean cross-domain accuracy.

\subsection{CFO Mitigation and Training-Budget Controls}
\label{sec:cfo_budget_results}
Fig.~\ref{fig:cfo} and Part~A of Table~\ref{tab:cfo_budget} evaluate frequency-offset sensitivity and mitigation on the unified 640-window per fold subset across $\nu\in[0,0.005]$ cycles per sample. Fixed-receiver cross-date identification remains resilient even without mitigation, retaining 88.90\% and 89.96\% versus 91.09\% at $\nu=0$ because envelope nonlinearities on a fixed front end survive phase rotation. Across unseen receivers, however, the lag-proportional phase rotation $\exp(\mathrm{j}2\pi\nu k)$ in~\eqref{eq:cfo} lowers unmitigated PRISM-RF from 75.25\% and 74.59\% at $\nu=0$ to 36.41\% and 38.90\% at $\nu=0.001$, equivalent to $25\text{~kHz}$ at $25\text{~MS/s}$, compared with 45.63\% and 47.24\% for unmitigated TFMix, and $\nu=0.005$ degrades both below 33\%. Incorporating CFO augmentation sustains flat resilience across the tested constant-CFO phase ramps, achieving 65.95\% and 66.62\% on joint shift and 65.35\% and 65.83\% on cross-receiver shift, exceeding CFO-augmented TFMix at 60.62\% and 58.26\% joint and 60.99\% and 58.72\% receiver by 4.36 to 8.36 percentage points across all nonzero offsets. Matched blind periodic-preamble compensation via~\eqref{eq:cfo_comp} achieves near-exact invariance across $\nu\in[0,0.005]$ at 62.19\% to 62.32\% joint, 61.46\% to 61.49\% receiver, and 91.15\% to 91.16\% cross-date macro-F1.

Comparing $\nu=0$ scores across rows in Part~A clarifies the role of frequency-offset cues and preprocessing alignment in quasi-static Wi-Fi captures. Applying blind preamble de-rotation at test time without retraining lowers clean subset joint F1 to 37.89\%, whereas matched training and testing recovers 62.19\% and CFO augmentation reaches 66.76\%, with full-test-set clean counterparts of 38.06\%, 62.04\%, 66.38\%, and 75.38\%. The sharp drop from 62.19\% under matched compensation to 37.89\% under test-only compensation partly reflects a training-testing distribution mismatch when de-rotated waveforms are evaluated by a classifier trained on uncompensated preambles. Meanwhile, the remaining clean gap relative to unmitigated PRISM-RF indicates that net baseband linear phase ramps carry discriminative information in stationary WiSig recordings; because observed CFO combines transmitter and measurement-receiver local-oscillator offsets together with any propagation-induced Doppler shift, these experiments do not establish that the removed frequency-offset cue originates solely from the transmitter oscillator. Stripping or randomizing linear phase ramps therefore trades static frequency-offset cues for invariance to constant CFOs: uncompensated PRISM-RF suits stationary deployments with stable frequency alignment, whereas CFO-augmented or matched blind-compensated PRISM-RF targets mobile SAGIN links subject to quasi-constant carrier offsets over short burst preambles, with time-varying Doppler rates and relay cascades left for future study.

Part~B of Table~\ref{tab:cfo_budget} evaluates optimization under matched epoch budgets. Extending TFMix from 32 to 40 epochs yields 69.24\%, 68.39\%, and 89.12\% clean macro-F1 alongside 27.41\% at 0~dB and 52.51\% under 25\% burst masking, trailing default 40-epoch PRISM-RF by 6.14, 5.43, and 2.06 clean points and by 24.63 and 25.98 stress points. Restricting PRISM-RF to an equal $24{+}8{=}32$-epoch cap attains 74.86\%, 73.31\%, and 90.94\% clean F1, 51.47\% at 0~dB, and 78.12\% under burst masking, surpassing both 32-epoch and 40-epoch TFMix by more than 4.9 points on unseen receivers. Extending the standalone IQ backbone from 32 to 40 epochs slightly reduces clean generalization to 73.81\%, 72.16\%, and 89.42\% and lowers 0~dB F1 from 42.25\% to 40.86\%, indicating that Stage-2 gains derive from the anchored phase-differential residual rather than extra training epochs.

\subsection{Class-Level Errors, Representation Geometry, and Calibration}
\label{sec:diagnostics}
Pooled confusion matrices in Fig.~\ref{fig:confusion} show that PRISM-RF resolves persistent inter-emitter confusions rather than merely rescaling easy classes. On the hardest device pair where transmitter~3 is misclassified as transmitter~4, PRISM-RF lowers error rates relative to TFMix from 26.27\% to 17.58\% on joint shift and from 28.30\% to 23.03\% on cross-receiver shift, whereas FAN-IB reduces this single pair at the expense of broad off-diagonal dispersion across transmitters~1, 6, and 9. Fig.~\ref{fig:outputspace} projects the ten-class softmax output probability vectors on 800 unseen joint-F0 windows from a single representative seed to illustrate decision-simplex separation and prediction confidence qualitatively. On this same single-fold, single-seed subset, Euclidean Silhouette scores in the penultimate latent space are consistent with improved upstream clustering prior to the linear head, where the 288-dimensional embedding $[h_\theta(X),v(X)]$ of PRISM-RF attains $0.117$ compared with $0.104$ for TFMix, $0.068$ for Mixup, $0.064$ for FAN-IB, $0.009$ for CORAL, $0.007$ for ERM, $0.006$ for MMD, and $-0.007$ for DANN, alongside $0.392$ versus $0.261$ for TFMix on the output simplex; because these geometry metrics are computed from one fold and seed, they serve as illustrative diagnostics complementing the multi-fold classification results.

Reliability diagrams and selective risk-coverage curves in Figs.~\ref{fig:calibration} and~\ref{fig:risk} quantify uncertainty quality for multi-observer SAGIN fusion. Hard-label baselines such as FAN-IB fall below the diagonal due to overconfidence on unseen receivers, whereas soft-label mixing in TFMix and the Stage-1 backbone lies above the diagonal due to interpolation-induced underconfidence. Training Stage~2 on unmixed source windows with confident-teacher anchoring and $L_2$ residual regularization aligns reliability curves closely with the diagonal, cutting cross-date negative log-likelihood and ECE from 0.453 and 0.186 to 0.329 and 0.096 and achieving lower joint ECE of 0.099 than TFMix at 0.106 and FAN-IB at 0.132. Acting on the top 60\% most confident windows in Fig.~\ref{fig:risk} reduces PRISM-RF selective error below 10\% on unseen receivers and below 2\% across dates.

\subsection{Computational Complexity and Latency Characterization}
PRISM-RF comprises 301,169 parameters and executes 9.47 million convolutional and linear multiply--accumulate operations per window, consisting of 9.04M in the backbone and 0.43M across the 13,611-parameter PDR and gate modules, a 4.73\% parameter addition. TFMix requires 259,722 parameters and 11.58M operations, MSCAN-SDG requires 130,282 parameters and 10.41M operations, and FAN-IB requires 151,761 parameters and 5.30M operations. Individual-window batch-one GPU inference latency on the RTX 5060~Ti, which governs immediate per-burst turnaround without queueing, averages 2.80~ms during campaign evaluation and 3.26~ms median in isolated profiling, split between 2.30~ms in the backbone and 0.63~ms in the PDR pathway, compared with 1.07~ms for TFMix and 0.90~ms for FAN-IB. At batch size one with $L=256$, this single-window latency is dominated by sequential kernel-launch and memory-round-trip overhead across PRISM-RF's 50 convolutional layers, including 25 depthwise and dilated branches, and 21 normalization layers versus 12 dense convolutions and 6 batch-normalization layers in TFMix. When monitoring pipelines buffer multiple bursts across time or concurrent receiver streams, batched execution increases aggregate throughput rather than reducing individual-window turnaround latency, amortizing launch overhead to $0.116\text{~ms}$ per window at batch size 32 and $0.032\text{~ms}$ per window at batch size 128, or more than $31{,}000$ windows per second.

\section{Conclusion}
This paper presented PRISM-RF for cross-domain RF fingerprinting toward emitter attribution in heterogeneous SAGIN monitoring. Coupling a multi-scale multiplicative IQ backbone with a feature-gated, bounded phase-differential residual under decoupled two-stage source-only training preserves fine-grained waveform geometry while supplying phase-rotation-invariant corrective evidence, preserving high-margin backbone predictions, and limiting branch co-adaptation. Evaluations across twelve WiSig ManyRx holdouts and twenty baselines demonstrate consistent cross-domain identification gains over TFMix, improved probability calibration, and strong resilience to heavy noise and sample loss, while CFO augmentation and blind periodic-preamble compensation substantially improve robustness to constant frequency offsets at the expense of static frequency-offset cues on clean captures. Because empirical evaluation here uses direct Wi-Fi transmissions in WiSig rather than live or replayed jammer emissions, these results establish cross-domain transmitter identification as a step toward forwarding-hardware attribution rather than a direct validation of end-to-end forwarding scenarios. Future work will extend this framework to over-the-air relay and navigation meaconing testbeds incorporating upstream receiver cascades, open-set emitter rejection, and joint direct-plus-forwarded signal separation.

\end{document}